%% file: main.tex
\documentclass{article} % For LaTeX2e
\usepackage[preprint]{neurips_2026}

\input{math_commands.tex}

\usepackage{hyperref}
\usepackage{url}
\usepackage{amssymb} 
\usepackage{booktabs}
\usepackage{algorithm}
\usepackage{algorithmicx}
\usepackage{algpseudocode}
\usepackage{subcaption}
\usepackage{graphicx}
\usepackage{enumitem}
\usepackage{multirow}
\usepackage{comment}

\newtheorem{proposition}{Proposition}

\newtheorem{proof}{Proof}

\title{BOLT-KV: Rethinking KV Movement in \\ Confidential LLM Serving}

\author{Tsubasa Takahashi\thanks{\texttt{tsubasa.takahashi@acompany-ac.com}} \qquad Shumpei Shiina \qquad Haruka Takahashi \qquad Takuya Hayashi\\
\\
Acompany Co., Ltd.
}

\begin{document}

\maketitle

\begin{abstract}
Large language model (LLM) serving moves key-value (KV) caches between GPU and CPU memory to support long contexts and concurrent requests. 
While one request's cache moves in the background, other requests rely on small CPU--GPU transfers to continue decoding.
Confidential computing (CC) protects data during execution and CPU--GPU communication, but can reduce transfer concurrency.
On an H100 GPU with CC enabled, background KV movement reduces vLLM decoding throughput by roughly 30\% relative to no movement, while the same background transfer workload leaves a non-CC comparison system near baseline.
We identify two CC-associated interference modes: CUDA's legacy default stream can delay otherwise unrelated foreground operations, and bulk transfers can delay small transfers in the same direction even on separate streams.
Foreground delay closely follows the time remaining until the active transfer completes, and stream isolation can shift the bottleneck to output readback.
We present \textbf{BOLT-KV}, which removes avoidable legacy-stream coupling and divides selected KV movement into separately submitted, byte-bounded chunks.
The resulting boundaries create opportunities for foreground work while preserving transfer order and completion dependencies.
During GPU-to-CPU KV movement, BOLT-KV raises SGLang throughput from 78.5\% to 99.7\% of its no-movement baseline and reduces p99 inter-token latency from 101 to 8 ms.
On vLLM's KV-store backend, throughput rises from 80.1\% to 88.5\% of its no-movement baseline, while p99 latency falls from 74 to 41 ms.
BOLT-KV also reduces foreground disruption during the CPU-to-GPU KV restoration transfers, allowing protected KV movement to coexist more effectively with latency-sensitive confidential serving.
\end{abstract}

\input{010_intro}
\input{020_background}
\input{030_problem}
\input{040_proposal}
\input{050_eval}
\input{070_conclusion}

%\clearpage

\bibliography{references}
\bibliographystyle{abbrv}

\clearpage

\appendix
\section*{Appendix}
%You may include other additional sections here.
\input{091_app_problem}
\input{092_app_proposal}
\input{093_app_eval}

\end{document}

%% file: math_commands.tex
\usepackage{amsmath,amsfonts,bm}

\def\eqref#1{equation~\ref{#1}}
\def\1{\bm{1}}

\DeclareMathAlphabet{\mathsfit}{\encodingdefault}{\sfdefault}{m}{sl}
\SetMathAlphabet{\mathsfit}{bold}{\encodingdefault}{\sfdefault}{bx}{n}

%% file: 010_intro.tex
\section{Introduction}
\label{sec:introduction}

Large language model (LLM) serving is increasingly constrained by key-value (KV) cache capacity, motivating systems that extend GPU memory with host memory, storage, or remote tiers~\citep{kwon2023vllm,sheng2023flexgen,qin2025mooncake,cheng2025lmcache}.
KV tiering moves state in both directions: out of GPU memory when a request's cache is evicted, and back when it is restored, while other requests continue decoding.

Consider saving one request's KV cache to CPU memory while other requests generate tokens.
The bulk cache transfer is optional to those requests' current decode steps, whereas they still require small readbacks from GPU memory to CPU memory (device-to-host, D2H) to produce their next outputs.
Conventional serving therefore attempts to keep KV movement from delaying decoding by issuing it asynchronously and overlapping it with computation.

Confidential computing (CC) protects sensitive LLM inputs and state on shared cloud infrastructure, including CPU--GPU communication, but can make transfers more expensive and less concurrent, and cause transfer calls to block the issuing CPU thread~\citep{park2026confidential,yin2026serialized,asad2026benchmarking}.
On an H100 GPU with CC enabled~\citep{nvidia_h100_cc}, background D2H KV transfers reduce vLLM decoding throughput by roughly 30\%, while the same background transfer workload leaves throughput near baseline on a comparison system without CC (NonCC).
The question is where this interference enters the serving path and whether stream isolation is sufficient to remove it.

\begin{figure}[t]
    \centering
    \includegraphics[width=.95\linewidth]{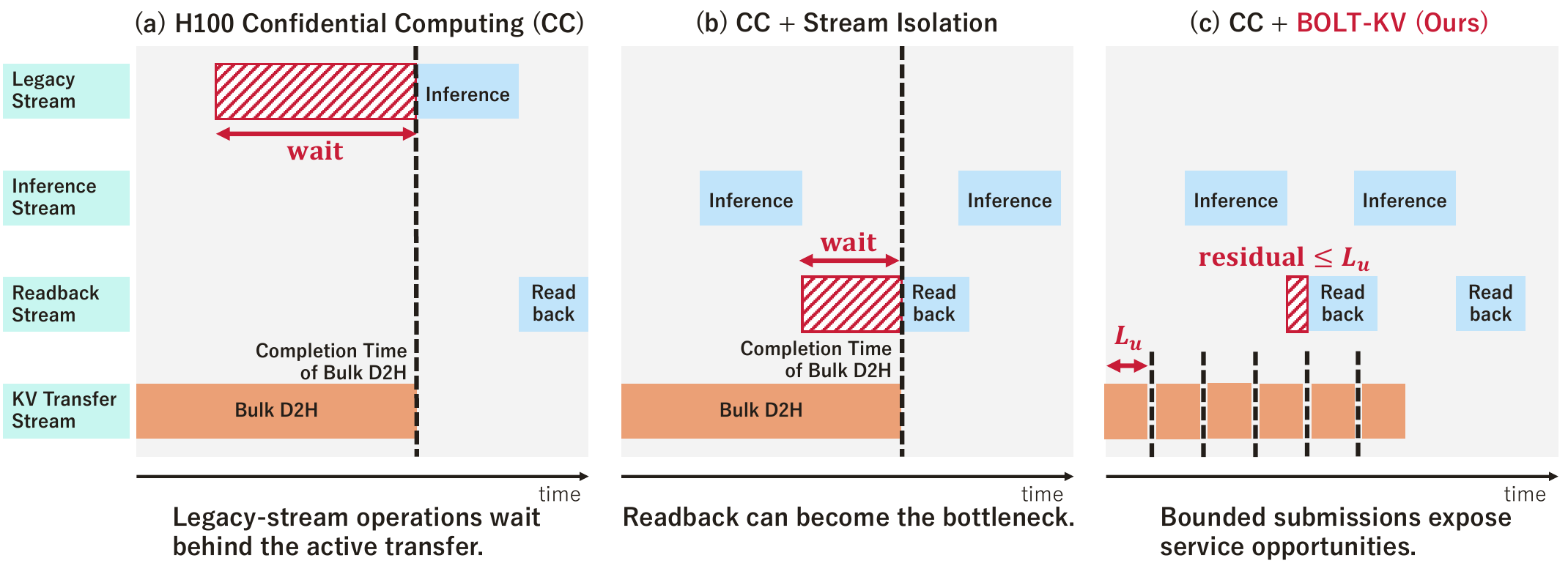}
    
    \caption{
        \textbf{Interference from background KV movement and BOLT-KV's bounded submissions.}
        (a) An active bulk D2H transfer blocks legacy-stream operations.
        (b) Stream isolation removes this coupling, but mandatory D2H readback can still wait behind a same-direction transfer.
        (c) BOLT-KV introduces boundaries between submissions, creating opportunities for readback to proceed without explicitly prioritizing foreground work; servicing readback delays subsequent KV movement.
    }
    \label{fig:bolt_kv_overview}
\end{figure}

Our experimental study directly measures bulk transfers and small foreground operations without the serving software stack, revealing two distinct interference modes (Figure~\ref{fig:bolt_kv_overview}).
First, CUDA's legacy default stream can implicitly synchronize with blocking streams, causing otherwise unrelated foreground operations to wait behind an active transfer; we call this \emph{legacy-stream-dependent interference} (Figure~\ref{fig:bolt_kv_overview}(a)).
Second, even after inference is moved to an explicit non-blocking stream, a small D2H readback can still wait behind a bulk D2H KV transfer.
We call this \emph{same-direction occupation interference} (Figure~\ref{fig:bolt_kv_overview}(b)), and observe the symmetric effect during restoration, where bulk host-to-device (H2D) KV movement delays foreground H2D input transfers.

When a small foreground operation is delayed by an active bulk transfer, its added latency is approximately equal to the time remaining until that transfer completes.
By contrast, small copies in the opposite direction on an explicit non-blocking stream do not show this pattern.
In vLLM, when inference runs on an explicit non-blocking stream instead of the legacy stream, most of the movement-induced delay before inference disappears.
The main bottleneck then shifts to the mandatory output readback.
Together, these results indicate that foreground delay is tied to how long the current transfer remains active, rather than to aggregate transfer bandwidth.

We present \textbf{BOLT-KV} (\emph{Boundary-Oriented Low-latency Transfers for KV Cache Movement}).
BOLT-KV removes avoidable legacy-stream coupling when needed.
It also divides selected KV movement into separately submitted chunks under a byte ceiling, which we call \emph{bounded submissions}.
As illustrated in Figure~\ref{fig:bolt_kv_overview}(c), BOLT-KV submits the next chunk only after the current chunk reaches a backend-specific issuance boundary.
This creates opportunities for foreground work to proceed between chunks.
BOLT-KV preserves transfer order and completion dependencies without deliberate idling or explicit foreground prioritization.
It changes how selected KV movement executes, not whether state is preserved, restored, or recomputed.

We implement BOLT-KV in vLLM~\citep{kwon2023vllm} and SGLang~\citep{zheng2024sglang}.
During D2H eviction, BOLT-KV improves serving throughput and reduces p99 inter-token latency (ITL) from 101 to 8\,ms on SGLang and from 74 to 41\,ms on vLLM's KV-store backend.
We separately evaluate the H2D transfer component of restoring an 8K-token prefix while unrelated requests continue decoding.
Compared with restoring the same KV cache in one coarse submission, BOLT-KV more than doubles foreground progress during recovery and substantially reduces tail latency.
Recomputing the prefix KV cache (Reprefill) completes recovery sooner at this operating point, while BOLT-KV Restore better preserves foreground responsiveness, exposing a trade-off between recovery completion and disruption to concurrent serving.

\noindent
\textbf{Contributions.}
Our contributions are summarized as follows:
\begin{itemize}[nosep, leftmargin=0.5cm]

\item \textbf{Problem discovery and characterization.}
We identify two CC-associated interference modes in KV tiering transfers: legacy-stream-dependent and same-direction occupation interference.
Foreground delay tracks the remaining duration of active movement, and stream isolation can shift the bottleneck downstream.

\item \textbf{BOLT-KV.}
We combine stream isolation with bounded submissions issued across
backend-specific issuance boundaries.
BOLT-KV preserves the selected KV data, transfer order, and logical
completion dependencies without deliberate idling or a foreground-priority gate.

\item \textbf{Coexistence of KV tiering transfers and latency-sensitive
confidential serving.}
BOLT-KV reduces interference from both D2H eviction and H2D restoration.
During the measured 8K-token recovery, Reprefill completes sooner, whereas BOLT-KV Restore substantially reduces foreground tail latency and more than doubles foreground progress relative to one coarse restore.

\end{itemize}

More broadly, our results show that protected data movement should be treated as a first-class systems concern in confidential LLM serving, rather than as a background implementation detail.
Controlling transfer granularity and issuance boundaries provides a practical path toward confidential memory hierarchies that extend GPU memory while preserving latency-sensitive serving.

%% file: 020_background.tex
\section{Background and Related Work}
\label{sec:preliminaries}

\noindent
\textbf{KV Movement in LLM Serving.}
KV-cache capacity limits LLM serving~\citep{kwon2023vllm}, motivating
host-memory, storage, and remote
tiers~\citep{sheng2023flexgen,qin2025mooncake,cheng2025lmcache}, as well as
work on offloaded attention and retrieval
~\citep{hao2025omnikv,mao2026icecache,wu2026louiskv,liu2026freekv},
eviction and compression~\citep{qin2025cake,staniszewski2026kvtc},
cache reuse and placement~\citep{zheng2024sglang,yuan2026dualmap},
benchmarking~\citep{li2025scbench}, sparse offloading~\citep{dynamicinfer2026} and MoE scheduling
~\citep{semanticparallelism2026}.
BOLT-KV instead studies interference caused by executing already-selected
KV transfers under confidential GPU execution, without changing cache
selection or the restore-versus-recompute policy.

\noindent
\textbf{Confidential GPU Execution.}
Prior work reports higher transfer cost, reduced concurrency, and host-side blocking for protected CPU--GPU communication~\citep{park2026confidential}.
\citep{asad2026benchmarking} also evaluate SGLang with a CC-aware asynchronous D2H readback worker.
\citep{yin2026serialized} characterize this path as a serialized, high-setup-cost channel and study CC-aware scheduling and offload policies; PipeLLM instead overlaps encryption with computation~\citep{tan2025pipellm}.
BOLT-KV addresses a complementary problem: how an already-selected bulk KV transfer delays foreground work, and how partitioning that transfer reduces the interference.

\noindent
\textbf{Interference and Granularity.}
CUDA streams order operations without guaranteeing concurrency, and
asynchronous APIs may still block the
host~\citep{nvidia_cuda_programming_guide,nvidia_cuda_runtime_api}.
Strait models input-transfer waiting but omits downstream-transfer
interference for small outputs in its target workloads
~\citep{zhao2026strait}; we show that small readbacks can remain a
bottleneck behind protected bulk transfers.
Sarathi-Serve chunks prefill computation~\citep{agrawal2024sarathi},
while ChunkFlow chunks H2D weight prefetching and explicitly yields to
collectives at chunk boundaries~\citep{meng2026chunkflow}.
BOLT-KV instead combines stream isolation with bounded submissions issued
across backend-specific issuance boundaries, without a foreground-detecting gate.

%% file: 030_problem.tex
\section{Problem Discovery and Formulation}
\label{sec:problem}

This section aims to identify where optional KV movement interferes with latency-critical foreground execution under CC, what property of active movement predicts the resulting delay, and whether stream isolation removes or relocates the bottleneck.

KV-tiering systems optimize movement beyond GPU memory \citep{qin2025mooncake,cheng2025lmcache}, while GPU-CC studies expose serialized and host-blocking transfers \citep{park2026confidential,yin2026serialized}.
What remains unclear is how these effects interact on the serving critical path.
Using end-to-end serving and framework-independent probes, we identify two CC-associated interference modes with a shared residual-occupation signature.

\subsection{CC-Associated Slowdown}
\label{sec:problem_slowdown}

We run vLLM~\citep{kwon2023vllm} serving Qwen3-8B\footnote{\url{https://huggingface.co/Qwen/Qwen3-8B}} with four decoding requests and a fixed background D2H trace representative of KV eviction.
Let $R=\Theta_M/\Theta_0$ denote serving throughput relative to the corresponding no-movement baseline.
Under the same offered trace, CC throughput falls to $R=0.701$, whereas a NonCC comparison remains at $R=1.001$.
Even under a pre-registered $4.5\times$-pressure NonCC control, throughput remains at $R=0.981$ and active input-H2D p99 at $0.24$\,ms (Appendix~\ref{app:matched_occupancy}).
The reported D2H host-call occupancy (the fraction of the window spent inside movement host calls) is $0.583$ on CC and $0.022$ on NonCC, despite identical offered work.
During active D2H movement, foreground input-H2D p99 is $122.5$\,ms on CC but only $0.294$\,ms on NonCC\footnote{The CC host uses driver 595.71.05 and the NonCC host 610.43.02; VM configurations also differ. We therefore describe the cross-system contrast as CC-associated rather than attributing it solely to enabling CC.}.
These differences motivate framework-independent probes of where the delay enters foreground execution.

\subsection{Two Interference Modes}
\label{sec:problem_modes}

The legacy default stream implicitly synchronizes with blocking streams; an explicit non-blocking stream avoids this coupling.
We remove the serving framework and place a bulk mover and small victim operations in one CUDA context.
Victims are H2D copies, D2H copies, and trivial kernel launches with no dependency on the moved data.
We vary stream placement and measure host-call latency for operations issued while bulk movement is active.
Table~\ref{tab:problem_characterization} summarizes the D2H-mover results; additional configurations appear in Appendix~\ref{app:mechanism_details}.

\begin{table}[t]
\centering
\small
\setlength{\tabcolsep}{3pt}

\caption{
Stream-dependent and same-direction interference are distinct; stream isolation reveals a downstream readback bottleneck.
\textbf{(a)} Active host-call p99 in framework-independent probes.
\textbf{(b)} Mean movement-induced host-visible excess at selected vLLM boundaries relative to matched no-movement controls.
Rows in (b) are diagnostic, not additive components of iteration latency.
}

\begin{subtable}[t]{0.48\linewidth}
\centering
\caption{Small operations during bulk D2H.}
\label{tab:problem_modes}
\begin{tabular}{@{}llr@{}}
\toprule
\textbf{Probe}
& \textbf{Stream}
& \textbf{p99 (ms)} \\
\midrule
H2D copy      & non-blocking & \textbf{0.142} \\
H2D copy      & legacy       & 88.44 \\
Kernel launch & legacy       & 88.42 \\
D2H copy      & explicit     & 88.36 \\
\bottomrule
\end{tabular}
\end{subtable}
\hfill
\begin{subtable}[t]{0.48\linewidth}
\centering
\caption{Stream isolation shifts exposure in vLLM.}
\label{tab:pbsi_probe}
\begin{tabular}{@{}lrr@{}}
\toprule
\textbf{Metric}
& \textbf{Stock}
& \textbf{PBSI} \\
\midrule
Input-side excess (ms/iter)
& 0.960 & \textbf{0.030} \\
Readback excess (ms/iter)
& 0.559 & 2.567 \\
\bottomrule
\end{tabular}
\end{subtable}

\label{tab:problem_characterization}
\end{table}

\noindent
\textbf{Mode~I: legacy-stream-dependent interference.}
During bulk D2H movement, H2D copies and kernel launches on the legacy
CUDA stream incur approximately $88$\,ms p99 latency.
Moving the H2D victim to an explicit non-blocking stream removes this stall.
The affected operation therefore need not itself be D2H: legacy-stream coupling provides one route from protected movement into foreground execution.

\noindent
\textbf{Mode~II: same-direction occupation interference.}
A small D2H copy remains delayed even on its own explicit stream.
For movement unit $u$, let $[a_u,c_u)$ denote its recorded interval from submission entry to observed completion.
For a foreground operation issued at $t$, define its remaining runtime-visible movement occupation as
\begin{equation}
    \rho_u(t)=
    \begin{cases}
        c_u-t, & a_u\le t<c_u,\\
        0,     & \text{otherwise}.
    \end{cases}
    \label{eq:residual_occupation}
\end{equation}
For victims whose source is ready at issue, we model excess host-call latency as
\begin{equation}
    X_o(t)=\beta_\kappa+\alpha_\kappa\rho_u(t)+\varepsilon_o(t),
    \label{eq:exposure_model}
\end{equation}
where $\kappa$ identifies the operation, direction, stream, and configuration.
For explicit-stream D2H victims, $\alpha=1.001$ with $R^2\simeq1$: across the tested victim sizes, excess latency closely tracks the remaining active D2H movement.
Reversing the mover reverses the affected direction: explicit-stream H2D again gives $\alpha=1.001$ and $R^2\simeq1$, whereas explicit-stream D2H shows no such dependence.
Thus, Mode~II is direction-specific: D2H KV storage can delay output readback, while H2D restoration can delay foreground input transfer.

Mode~I and Mode~II arise through different runtime conditions but share the same residual-occupation signature.

\subsection{Isolation Can Shift the Bottleneck}
\label{sec:problem_relocation}

To test whether Mode~I alone explains the serving slowdown, we apply \emph{Protection-Boundary-Aware Stream Isolation (PBSI)}.
The inference path through sampling moves to one persistent explicit non-blocking stream, while output readback retains its existing stream and dependency on inference completion; the movement workload is unchanged.

Table~\ref{tab:pbsi_probe} shows that input-side excess falls from $0.960$ to $0.030$\,ms per iteration, while excess at the mandatory output-readback boundary rises from $0.559$ to $2.567$\,ms.
Thus, removing legacy-stream exposure can reveal a downstream same-direction bottleneck.
These measurements show where delay is observed along the runtime path, but do not provide an additive causal decomposition of the total slowdown among runtime or underlying CC components.

A conditional residual-occupation model explains this pattern.
If an upstream saving of $\delta$ advances a data-ready downstream operation by $\delta$ while the same movement interval remains active and its exposure coefficient remains $\alpha\simeq1$, then the downstream wait increases by approximately $\delta$.
Appendix~\ref{app:exposure_proofs} states these conditions formally.
The factorial experiment in Section~\ref{sec:eval-mechanism} tests the corresponding system-level consequence: stream isolation and bounded submissions address complementary sources of interference.

The key implication is that stream isolation changes one route of exposure without partitioning the active movement interval.
This motivates movement-unit duration as a separate control lever.

\subsection{Predictions}
\label{sec:problem_predictions}

Suppose a logical movement job is divided into separately issued units.
For an operation arriving during unit $u$,
\begin{equation}
    0<\rho_u(t)\le L_u,
    \qquad L_u=c_u-a_u.
    \label{eq:active_unit_residual}
\end{equation}
This bounds only the residual of the currently active unit, not total foreground waiting across subsequent units.
Whether shorter units improve foreground latency depends on what the runtime services at their boundaries.
We therefore make three empirical predictions.

\noindent
\textbf{P1 (Logical-job signature collapse).}
Bounded submissions should break the one-for-one dependence of foreground delay on the remaining duration of the full logical movement job.
Any residual dependence should shift toward the scale of the active bounded unit (Section~\ref{sec:eval-mechanism}).

\noindent
\textbf{P2 (Complementarity).}
Stream isolation removes Mode~I but leaves same-direction interference; bounded submissions shorten individual movement units but leave legacy-stream coupling intact.
When both modes are present, their combination should exhibit a positive interaction, improving serving by more than the sum of their separate
effects (Section~\ref{sec:eval-mechanism}).

\noindent
\textbf{P3 (Bounded bytes, unbounded tail).}
A byte ceiling limits submitted bytes per unit, not foreground waiting time, and service at the next boundary is not guaranteed.
Tail latency should fall substantially while rare long waits may persist; no deterministic ITL bound follows (Section~\ref{sec:eval-serving}).

%% file: 040_proposal.tex
\section{BOLT-KV}
\label{sec:method}

This section develops BOLT-KV to reduce foreground interference from already-selected KV movement under CC without changing the surrounding KV lifecycle policy.
Guided by Section~\ref{sec:problem}, BOLT-KV combines stream isolation to remove legacy-stream coupling (Mode~I) with bounded submissions to shorten individual movement units (Mode~II).
It changes how selected KV movement executes while preserving the selected data, transfer order, and logical completion dependencies.

\subsection{Design Principle: Control the Active Submission Unit}
\label{sec:method_principle}

On the measured confidential-transfer paths, the protected host call spans nearly the entire recorded movement interval (Appendix~\ref{app:movement_occupation}).
Dividing one API call into multiple internal descriptors does not create an additional API-return boundary for the mover.
BOLT-KV therefore separates a logical movement job into bounded submissions, issuing each next unit only after its predecessor reaches the backend-specific issuance boundary defined in Section~\ref{sec:method_bounded}.

\subsection{Stream Isolation}
\label{sec:method_pbsi}

When latency-critical inference uses the legacy CUDA stream, BOLT-KV moves that path to one persistent explicit non-blocking stream.
In vLLM, the path from input H2D through CUDA-graph replay and sampling uses this stream, while output readback retains its existing copy stream and dependency on inference completion.

This removes the legacy-stream route of Mode~I without changing the readback operation itself.
The stream is created before warmup and graph capture, and no additional synchronization is inserted between input transfer and computation.
SGLang already uses explicit streams on the measured path, so no additional stream isolation is required there; its existing CC-specific readback worker is left unchanged.
Implementation details are given in Appendix~\ref{app:pbsi_implementation}.

\subsection{Bounded Submissions and Issuance Boundaries}
\label{sec:method_bounded}

For each selected KV job, BOLT-KV partitions movement into ordered submissions under a byte ceiling $q_{\max}$ whenever backend granularity permits.
Indivisible objects remain intact even if one exceeds the ceiling.
The selected bytes, logical order, and completion dependencies are preserved.

BOLT-KV does not require a universal synchronization primitive.
Instead, each backend defines an \emph{issuance boundary} at which the next movement unit can be submitted.
The mover is work-conserving: it issues the next unit as soon as the preceding one reaches this boundary, without deliberate idling or a foreground-priority gate.
The concrete realization of this boundary differs across runtimes.

An issuance boundary determines when the next movement unit may be submitted; it does not redefine logical-job completion, which remains governed by the backend's existing completion semantics.
These boundaries create opportunities for foreground service, but do not guarantee that foreground work is selected next.

\subsection{Instantiation}
\label{sec:method_instantiation}

We instantiate BOLT-KV in SGLang and vLLM; detailed issuance and completion semantics are given in Appendix~\ref{app:bounded_implementation}.

\noindent
\textbf{SGLang.}
SGLang~\citep{zheng2024sglang} already uses explicit streams on the measured path, so only bounded byte-addressable submissions are added.
The mover advances at protected D2H host-call return; at 4\,MiB, host-call p50 is 1.052\,ms versus 1.056\,ms including completion, supporting this issuance boundary.

\noindent
\textbf{vLLM.}
Controlled replay in vLLM~\citep{kwon2023vllm} waits for unit completion, whereas its KV-store backend advances after each protected
\texttt{cuMemcpyBatchAsync} return while retaining its per-job completion event.
For Qwen3-8B, indivisible 2.25\,MiB KV blocks make the 4\,MiB setting one block per submission; H2D restoration uses the same block-granular policy in reverse.

\noindent
\textbf{Design implication.}
BOLT-KV accommodates different backend semantics, providing a path toward confidential memory hierarchies that preserve foreground responsiveness.
Issuance boundaries create service opportunities, not scheduling guarantees.

%% file: 050_eval.tex
\section{Empirical Evaluation}
\label{sec:evaluation}

Section~\ref{sec:problem} established the interference characterization.
Here we test P1 and P2 and the BOLT-KV mechanism (Section~\ref{sec:eval-mechanism}), measure end-to-end serving performance and P3 (Section~\ref{sec:eval-serving}), and evaluate H2D restoration under concurrent decoding (Section~\ref{sec:eval-restore}).

\noindent
\textbf{Setup.}
We evaluate the SGLang and vLLM instantiations from Section~\ref{sec:method_instantiation} on an NVIDIA H100 NVL with GPU confidential computing enabled.
Unless otherwise stated, experiments use Qwen3-8B in BF16, and results use 20 independent launches per configuration, with percentiles computed within launch before across-launch aggregation.
The headline experiments use $q_{\max}=4\,\mathrm{MiB}$, fixed before serving measurements; Appendix~\ref{app:q_selection} reports a separate calibration audit, and Section~\ref{sec:eval-serving} evaluates sensitivity to submission size.

\input{051_eval_mechanism}

\input{052_eval_serving}

\input{053_eval_restore}

\input{054_limitations}

%% file: 051_eval_mechanism.tex
\subsection{Mechanism-Level Validation}
\label{sec:eval-mechanism}

We first test whether BOLT-KV changes the interference signatures identified in Section~\ref{sec:problem} and whether its two components address complementary mechanisms, corresponding to P1 and P2.

\begin{figure}[t]
\centering
\begin{subfigure}[t]{0.48\linewidth}
    \centering
    \includegraphics[width=\linewidth]{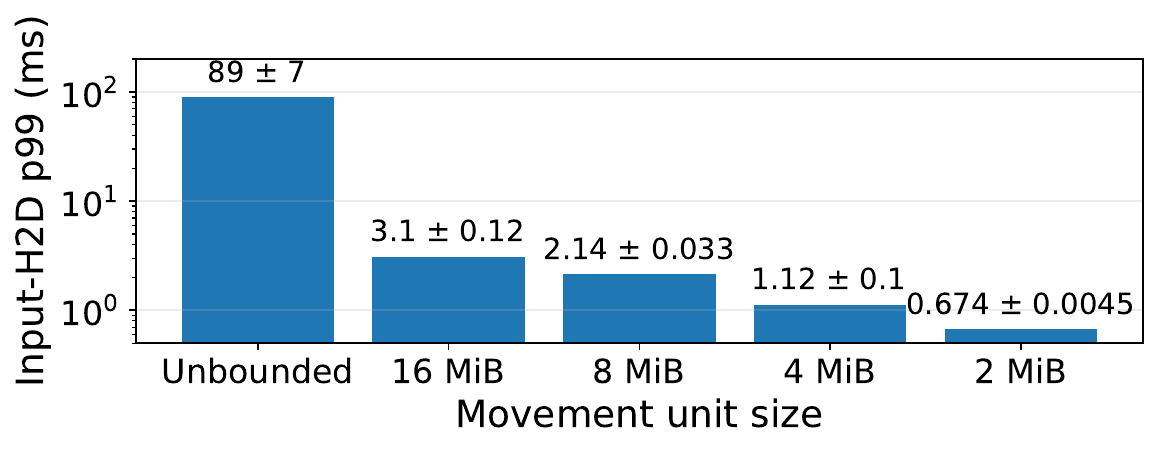}
    \caption{H2D victim latency versus submission size.}
    \label{fig:h2d-exposure}
\end{subfigure}
\hfill
\begin{subfigure}[t]{0.48\linewidth}
    \centering
    \includegraphics[width=\linewidth]{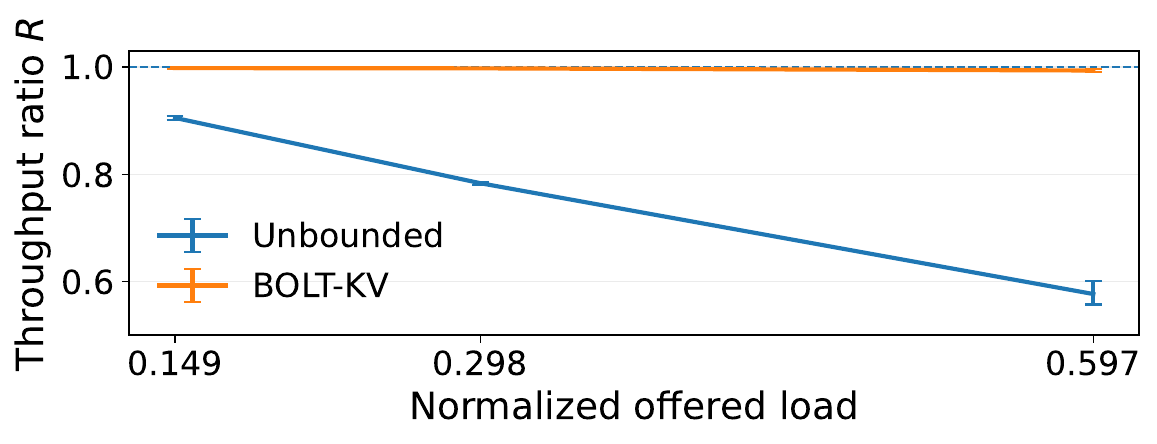}
    \caption{SGLang under increasing offered movement load.}
    \label{fig:sglang-pressure}
\end{subfigure}
\caption{
\textbf{(a)} Smaller bounded submissions sharply reduce H2D victim p99
under fixed total movement bytes.
\textbf{(b)} BOLT-KV sustains near-baseline foreground throughput as
movement pressure increases, while unbounded movement degrades serving;
throughput is normalized to the matched no-movement control and the
4\,MiB operating point is fixed.
Error bars and $\pm$ values denote across-launch mean $\pm$ SD of
per-launch statistics.
}
\label{fig:movement-serving-impact}
\end{figure}

\noindent
\textbf{P1: logical-job signature collapse.}
P1 predicts that bounded submissions should collapse the logical-job-scale dependence identified in Section~\ref{sec:problem}.
Table~\ref{tab:signature} tests this prediction at SGLang's mandatory readback.
With unbounded movement, readback excess has slope $1.006$ against the remaining logical-job duration ($R^2=0.989$).
With BOLT-KV, the slope falls to $0.002$ ($R^2=0.039$), while active readback p99 falls from $83.8$ to $1.51$\,ms.
Residual dependence remains at the active-unit scale (slope $0.733$, $R^2=0.44$), indicating that bounding shifts rather than
eliminates movement interference.
The reverse direction shows the same pattern (Figure~\ref{fig:h2d-exposure}).
With total movement bytes fixed, H2D victim p99 falls from $89$\,ms unbounded to $3.1$, $2.14$, $1.12$, and $0.67$\,ms for $16$, $8$, $4$, and $2$\,MiB submissions, respectively.
Its slope against the remaining logical job falls from $1.001$ to at most $0.004$ (Appendix~\ref{app:primitive_streams}).

\begin{table}[t]
\centering
\small
\setlength{\tabcolsep}{4pt}
\caption{
BOLT-KV collapses the logical-job occupation signature at SGLang's
mandatory readback (across-launch mean $\pm$ SD).
Slope and $R^2$ measure dependence of readback excess on the remaining
duration of the logical movement job.
}
\label{tab:signature}
\begin{tabular}{@{}lrr@{}}
\toprule
& \textbf{Unbounded} & \textbf{BOLT-KV} \\
\midrule
Slope vs.\ remaining job & $1.006\pm0.008$ & $\mathbf{0.0021\pm0.0004}$ \\
$R^2$                    & $0.989\pm0.027$ & $\mathbf{0.039\pm0.015}$ \\
Active readback p99 (ms) & $83.8\pm19.0$   & $\mathbf{1.51\pm0.03}$ \\
\bottomrule
\end{tabular}
\end{table}

\noindent
\textbf{P2: stream isolation and bounded submissions are complementary.}
Table~\ref{tab:factorial} crosses legacy/PBSI inference with
unbounded/bounded movement on vLLM controlled replay.
From the legacy/unbounded baseline, stream isolation alone increases
$R$ by $0.019$ and bounded submissions alone by $0.029$, whereas their
combination increases $R$ by $0.132$, giving a positive interaction of
approximately $+0.08$.
The latency results show why.
Stream isolation removes Mode~I but leaves readback exposed to
same-direction movement, increasing ITL p99 from $20.3$ to
$131.0$\,ms.
Bounding shortens active movement units but leaves the legacy-stream path
open.
Only their combination addresses both modes, reducing ITL p99 to
$12.1$\,ms versus $8.2$\,ms without movement.

\begin{table}[t]
\centering
\small
\setlength{\tabcolsep}{4pt}
\caption{
Complementarity of stream isolation and bounded submissions on
vLLM controlled replay.
$R$: mean [95\% CI]; no-movement ITL p99 is $8.2$\,ms.
Max ITL: mean of per-launch maxima.
}
\label{tab:factorial}
\begin{tabular}{@{}llrrr@{}}
\toprule
\textbf{Inference} & \textbf{Movement} & $R$
& \textbf{ITL p99} & \textbf{Max ITL} \\
\midrule
Legacy & Unbounded & $0.695$ [0.690, 0.699] & 20.3\,ms  & 852\,ms \\
Legacy & Bounded   & $0.724$ [0.721, 0.727] & 36.1\,ms  & 130\,ms \\
PBSI   & Unbounded & $0.714$ [0.711, 0.717] & 131.0\,ms & 244\,ms \\
PBSI   & Bounded   & $\mathbf{0.827}$ [0.822, 0.830]
                      & $\mathbf{12.1}$\,ms & $\mathbf{108}$\,ms \\
\bottomrule
\end{tabular}
\end{table}

\noindent
\textbf{Takeaway.}
BOLT-KV changes the scale and path of movement interference: bounded submissions collapse logical-job dependence toward the active-unit scale, while stream isolation removes a complementary legacy-stream path.
Their combination addresses both interference modes.

%% file: 052_eval_serving.tex
\subsection{End-to-End Serving Under D2H Movement}
\label{sec:eval-serving}

We next test whether the mechanism-level effects translate into
end-to-end serving.
SGLang uses controlled replay in which only optional movement execution changes, whereas vLLM exercises its KV-store backend under the runtime's existing KV lifecycle policy.

\begin{table}[t]
\centering
\small
\caption{
BOLT-KV improves serving throughput and tail latency under D2H movement at the 4\,MiB operating point.
SGLang uses controlled replay; vLLM uses its KV-store backend.
Each runtime is compared with its own matched control.
Max ITL: mean of per-launch maxima.
}
\label{tab:serving_results}
\begin{tabular}{lrrrr}
\toprule
& \multicolumn{2}{c}{\textbf{SGLang}}
& \multicolumn{2}{c}{\textbf{vLLM}} \\
\textbf{Metric}
& \textbf{Stock / Unbounded} & \textbf{BOLT-KV}
& \textbf{Stock / Unbounded} & \textbf{BOLT-KV} \\
\cmidrule(lr){1-1} \cmidrule(lr){2-3} \cmidrule(lr){4-5}
Throughput ratio $R$ & 0.785 & \textbf{0.997}
                     & 0.801 & \textbf{0.885} \\
ITL p99              & 101.4\,ms & \textbf{8.0\,ms}
                     & 73.7\,ms & \textbf{41.4\,ms} \\
Max ITL              & 217.5\,ms & \textbf{28.9\,ms}
                     & 280.2\,ms & \textbf{69.2\,ms} \\
\bottomrule
\end{tabular}
\end{table}

Table~\ref{tab:serving_results} shows substantial improvements in both runtimes.
On SGLang, BOLT-KV raises $R$ from $0.785$ to $0.997$ (95\% CI $[0.995,0.999]$) and reduces ITL p99 from $101.4$ to $8.0$\,ms.
On vLLM's KV-store backend, $R$ increases from $0.801$ to $0.885$ and ITL p99 falls from $73.7$ to $41.4$\,ms; the paired BOLT-KV/Stock throughput ratio is $1.106$ ($[1.098,1.112]$).

The result is not specific to the 4\,MiB operating point.
A separate vLLM sweep finds lower ITL p99 at every tested bounded size ($2.25$--$18$\,MiB), while throughput among bounded configurations decreases from $R=0.801$ at $2.25$\,MiB to $0.733$ at $18$\,MiB (Appendix~\ref{app:granularity}).

We also reproduce the throughput and ITL improvements on Llama-3.1-Nemotron-Nano-8B, whose different KV-block geometry lets the 4\,MiB ceiling group two 2\,MiB blocks per submission, indicating that the benefit is not specific to Qwen3-8B's single-block granularity (Appendix~\ref{app:second_model}).

\noindent
\textbf{Movement work and pressure.}
On SGLang, BOLT-KV completes essentially the same amount of movement as the unbounded baseline and, at high offered load, spends more time inside movement host calls.
Despite this, its serving advantage persists as movement pressure increases (Figure~\ref{fig:sglang-pressure}; Appendix~\ref{app:sglang_pressure}).
The vLLM KV-store backend lacks equivalent completed-byte instrumentation, so we do not make the same accounting claim there.

\noindent
\textbf{P3: bounded submissions reduce tails but do not bound them.}
BOLT-KV reduces ITL p99 by $12.6\times$ on SGLang and $1.8\times$ on vLLM, but rare long delays remain.
On SGLang, the mean per-launch maximum is $28.9$\,ms versus a $9.1$\,ms median because one launch contains an approximately $200$\,ms excursion; the 4\,MiB H2D probe likewise records an approximately $200$\,ms maximum despite p99 $1.12$\,ms.
At the highest offered load, BOLT-KV movement lateness reaches p99 $2.26$\,s and some launches retain backlog (Appendix~\ref{app:sglang_pressure}).

\noindent
\textbf{Takeaway.}
BOLT-KV improves end-to-end serving across SGLang and vLLM, with the benefit persisting under higher movement pressure.
On SGLang, this occurs with essentially unchanged completed movement work, supporting partitioning rather than reduced movement as the explanation.
Bounded submissions reduce tail latency but do not provide a deterministic latency bound.

%% file: 053_eval_restore.tex
\subsection{H2D Restoration Under Concurrent Serving}
\label{sec:eval-restore}

We compare three recovery methods.
\emph{Reprefill} recomputes the KV cache of an 8K-token prefix with prefix caching disabled, using vLLM's default chunked prefill with an 8192-token budget.
\emph{Stock Restore} transfers the preserved KV cache in one coarse H2D submission, whereas \emph{BOLT-KV Restore} transfers the same bytes using bounded submissions.
Both restore arms write identical prepared KV bytes to a validated GPU scratch destination, so the experiment measures the transfer component of restoration rather than resumed attention.

Each launch contains four recovery events six seconds apart.
We use 20 independent launches per method plus a no-recovery control.
\emph{Progress during recovery} measures foreground tokens produced during recovery relative to the control, while \emph{slot retention} measures foreground tokens over the full fixed observation slots.

\begin{table}[t]
\centering
\small
\caption{
Recovery under concurrent serving.
BOLT-KV reduces foreground disruption while exposing a trade-off with completion time.
Recovery time is the mean; Max ITL is the mean of per-launch maxima over the fixed observation slots.
}
\label{tab:recovery-comparison}
\begin{tabular}{lrrr}
\toprule
\textbf{Metric} & \textbf{Reprefill}
& \shortstack[r]{\textbf{Stock Restore}}
& \shortstack[r]{\textbf{BOLT-KV Restore}} \\
\midrule
Recovery time (mean)
  & \textbf{457.6\,ms} & 1049.8\,ms & 799.5\,ms \\
Progress during recovery
  & 7.6\% & 9.9\% & \textbf{22.7\%} \\
Slot retention
  & \textbf{92.8\%} & 89.1\% & 89.8\% \\
ITL samples $>100$\,ms
  & 0.149\% & 0.149\% & \textbf{0\%} \\
Max foreground ITL
  & 546.8\,ms & 652.4\,ms & \textbf{47.3\,ms} \\
\bottomrule
\end{tabular}
\end{table}

Table~\ref{tab:recovery-comparison} reveals different rankings depending on the recovery objective.
\begin{itemize}[nosep, leftmargin=0.5cm]
    \item \textbf{Recovery completion.} Reprefill completes fastest. Median recovery times are $457$, $690$, and $761$\,ms for Reprefill, Stock Restore, and BOLT-KV Restore, respectively (Appendix~\ref{app:recovery}); the larger Stock mean is driven by one approximately $7$\,s stall. BOLT-KV Restore therefore does not minimize recovery time.
    \item \textbf{Aggregate foreground service.} Reprefill retains $92.8\%$ of foreground service over the fixed slots, compared with $89.1\%$ for Stock Restore and $89.8\%$ for BOLT-KV Restore.
    \item \textbf{Foreground disruption during recovery.} BOLT-KV Restore more than doubles foreground progress relative to Stock Restore ($22.7\%$ versus $9.9\%$). It records no ITL above $100$\,ms and reduces mean launch-maximum ITL to $47.3$\,ms, compared with $652.4$\,ms for Stock Restore and $546.8$\,ms for Reprefill.
\end{itemize}

\noindent
\textbf{Takeaway.}
Recovery completion and foreground responsiveness are distinct
objectives.
Reprefill favors completion time and aggregate service, whereas BOLT-KV
Restore shifts the trade-off toward foreground responsiveness, with
greater progress during recovery and much smaller tail stalls.

%% file: 054_limitations.tex
\noindent
\textbf{Limitations.}
Our evaluation has several limitations that constrain the scope and generality of the conclusions.
We evaluate one H100 NVL CC platform and selected workloads; Blackwell-generation platforms remain untested.
The CC and NonCC systems differ in driver and VM configuration, so their contrast is CC-associated rather than causal, and we cannot locate the mechanism inside NVIDIA's closed CC implementation.
SGLang uses controlled replay, and restoration is evaluated on scratch memory rather than resumed attention.
Finally, bounded submissions reduce interference at the tested loads but do not provide a deterministic latency bound or demonstrate a higher maximum sustainable movement rate.

%% file: 070_conclusion.tex
\section{Conclusion}
\label{sec:conclusion}

We identify two ways in which background KV movement can delay latency-sensitive serving under confidential computing.
Legacy-stream coupling can stall otherwise unrelated operations, while bulk transfers can delay smaller foreground transfers in the same direction even on separate streams.
In both cases, the added delay is closely tied to how long the active transfer remains.
BOLT-KV addresses these effects by removing avoidable legacy-stream coupling and dividing selected KV movement into byte-bounded submissions.
Across SGLang and vLLM, this improves serving throughput and tail latency without changing the surrounding KV lifecycle policy.
During CPU-to-GPU KV restoration, BOLT-KV also improves foreground responsiveness, showing that recovery completion time and disruption to concurrent serving are distinct objectives.

More broadly, our results show that protected data movement should be treated as a first-class systems concern in confidential LLM serving.
How transfers are divided and when the next transfer is issued directly affect foreground responsiveness.
BOLT-KV shows that memory can be extended beyond the GPU without letting background KV movement dominate latency-sensitive serving.

%% file: 091_app_problem.tex
\section{Mechanism Characterization Details}
\label{app:mechanism_details}

This appendix gives the measurement conventions, controls, and model supporting Section~\ref{sec:problem}.
Each experimental block uses its own workload and reference measurements; absolute latencies are compared within a block.

\subsection{Measurement Conventions}
\label{app:movement_occupation}
%\label{app:extended_formulation}

\noindent
\textbf{Timing boundaries.}
For a movement unit $u$, $a_u$ is submission entry, $r_u$ is host-call return, and $c_u$ is observed completion.
Host-call duration is $r_u-a_u$, post-return drain is $c_u-r_u$, and the runtime-visible duration is $L_u=c_u-a_u$.
Observed completion is the completion-wait measurement boundary, not a hardware timestamp for the last transferred byte, and no interval is interpreted as physical Copy Engine ownership.

For the recorded D2H events above 128\,MiB, the host-call fraction
$(r_u-a_u)/L_u$ is 0.98--1.00.
Thus, almost all of the recorded movement interval lies inside the host call in this configuration.
This is an empirical property of the measured path, not a general equivalence between host return and device completion; it is consistent with prior observations of host blocking under GPU confidential computing~\citep{yin2026serialized}.

\noindent
\textbf{Victim latency.}
Victim latency is measured from host-call entry to return.
Completion waits are measured separately and, for explicit-stream victims, restricted to the victim's own stream; no device-wide synchronization is used.
A sample is \emph{active} if issued while bulk movement is in progress and \emph{inactive} otherwise.
Active-conditioned statistics are kept separate from unconditional and no-movement controls.

\noindent
\textbf{Residual-occupation predictor.}
For a victim issued at $t_o$ during movement unit $u$, the predictor is $\rho_u(t_o)=c_u-t_o$ (Equation~\ref{eq:residual_occupation}).
The active unit is identified from mover timestamps at victim issue and is never selected retrospectively from the observed victim delay.

\noindent
\textbf{Statistics.}
The independent process launch is the statistical unit.
Percentiles are computed within launch and then summarized across launches as specified by each experiment.
Tables below distinguish means, medians, standard deviations, confidence intervals, and pooled descriptive statistics explicitly.

\subsection{CC--NonCC Comparison}
%\label{app:end_to_end}
\label{app:matched_occupancy}

Four requests decode continuously with Qwen3-8B under vLLM while a background mover replays a fixed D2H trace (685 events, 8.0\,GiB, fixed ordering and absolute release rule).
The primary comparison preserves offered events, byte counts, ordering, and release rule across hosts.

A second NonCC arm was pre-registered to increase movement pressure until the reported D2H host-call occupancy matched the CC value of $0.583$.
The release-gap scale was selected from a frozen grid using disjoint calibration seeds.
The most aggressive grid point reaches occupancy $0.099$; the grid was not extended, so this arm is reported as a $4.5\times$-pressure control, not an occupancy-matched comparison.
All 80 final launches on each host are valid and none were replaced.

\begin{table}[t]
\centering
\small
\setlength{\tabcolsep}{4pt}
\caption{
CC--NonCC serving comparison.
$R$ and $\Delta T_{\mathrm{iter}}$ are means with 95\% CIs over 20 matched launches, each movement arm normalized by its own contemporaneous no-movement control.
Reported D2H occupancy is the median across launches of the fraction of the window spent inside movement host calls.
Store-active input-H2D p99 is a pooled descriptive statistic (pooled $n$ in parentheses; no launch-level CI).
}
\label{tab:app_cc_noncc_controls}
\begin{tabular}{@{}lccc@{}}
\toprule
Metric & CC & \shortstack{NonCC\\same trace} &
\shortstack{NonCC\\$4.5\times$ pressure} \\
\midrule
Serving throughput ratio $R$
    & $0.701$ [0.697, 0.706]
    & $1.001$ [1.000, 1.002]
    & $0.981$ [0.981, 0.981] \\
$\Delta T_{\mathrm{iter}}$ (ms)
    & $+3.64$ [3.58, 3.70]
    & $-0.005$ [$-0.010$, $-0.002$]
    & $+0.135$ [0.132, 0.138] \\
Reported D2H occupancy
    & $0.583$ & $0.022$ & $0.099$ \\
Store-active input-H2D p99 (ms)
    & $122.5$ (6291) & $0.29$ (8081) & $0.24$ (30787) \\
\bottomrule
\end{tabular}
\end{table}

Table~\ref{tab:app_cc_noncc_controls} shows a large CC-associated contrast in foreground input-H2D latency, including against the
$4.5\times$-pressure NonCC control.
Active input-H2D p99 remains $0.24$--$0.29$\,ms on NonCC versus $122.5$\,ms on CC at the tested pressures.

The CC and NonCC hosts use drivers 595.71.05 and 610.43.02, respectively, and their VM configurations also differ.
We therefore describe the cross-system contrast as CC-associated rather than attributing it solely to enabling CC.

\subsection{Framework-Independent Probes}
\label{app:primitive_streams}

Two studies place a bulk mover and small victim operations in one process and one primary CUDA context, with no event dependency between mover and victim and no producer--consumer dependency on the moved data.
The first uses a bulk D2H mover (Table~\ref{tab:app_d2h_residual}); the second reverses the mover to H2D and includes D2H reference probes
(Table~\ref{tab:app_h2d_modes}).
Absolute latencies need not match across the two studies because they use separate release schedules.

\begin{table}[t]
\centering
\small
\setlength{\tabcolsep}{3.5pt}
\caption{
Bulk D2H mover.
Control is the across-launch median of within-launch host-call p50; active is the across-launch median of within-launch host-call p99.
Slope and $R^2$ are from Equation~\ref{eq:exposure_model} with $\rho_u$ as predictor.
$n$ is the number of independent launches retained after pre-defined validity checks.
}
\label{tab:app_d2h_residual}
\begin{tabular}{llrrrrr}
\toprule
Victim & Stream
& \shortstack{Control\\p50 (ms)}
& \shortstack{Active\\p99 (ms)}
& Slope & $R^2$ & $n$ \\
\midrule
H2D, 4100 B   & explicit & 0.0466 & 0.1415  & 0.0000 & 0.0006 & 17 \\
H2D, 4100 B   & legacy   & 0.0218 & 88.4355 & 1.0007 & 1.0000 & 19 \\
Kernel launch & legacy   & 0.0248 & 88.4235 & 1.0010 & 1.0000 & 19 \\
D2H, 4100 B   & explicit & 0.0578 & 88.3594 & 1.0010 & 1.0000 & 18 \\
D2H, 1 MiB    & explicit & 0.3282 & 90.1685 & 1.0012 & 1.0000 & 18 \\
\bottomrule
\end{tabular}
\end{table}

\begin{table}[t]
\centering
\small
\setlength{\tabcolsep}{3.5pt}
\caption{
Bulk H2D mover, with D2H reference probes from the same study.
Columns as in Table~\ref{tab:app_d2h_residual}.
}
\label{tab:app_h2d_modes}
\begin{tabular}{llrrrrr}
\toprule
Victim & Stream
& \shortstack{Control\\p50 (ms)}
& \shortstack{Active\\p99 (ms)}
& Slope & $R^2$ & $n$ \\
\midrule
\multicolumn{7}{l}{\textit{Bulk H2D mover}} \\
H2D    & legacy               & 0.0214 & 91.0159 & 1.0007 & 1.0000 & 19 \\
H2D    & explicit             & 0.0463 & 90.1310 & 1.0009 & 1.0000 & 18 \\
H2D    & backend low-priority & 0.0465 & 90.5097 & 1.0009 & 1.0000 & 19 \\
D2H    & legacy               & 0.0312 & 90.7039 & 1.0007 & 1.0000 & 20 \\
D2H    & explicit             & 0.0578 & 0.1467  & 0.0000 & 0.0005 & 17 \\
Kernel & legacy               & 0.0250 & 90.9436 & 1.0008 & 1.0000 & 18 \\
\midrule
\multicolumn{7}{l}{\textit{Bulk D2H reference probes}} \\
H2D    & legacy               & 0.0217 & 89.4631 & 1.0006 & 1.0000 & 19 \\
D2H    & explicit             & 0.0582 & 88.3618 & 1.0009 & 1.0000 & 19 \\
\bottomrule
\end{tabular}
\end{table}

Tables~\ref{tab:app_d2h_residual} and~\ref{tab:app_h2d_modes} show near-unit residual slopes for legacy-stream victims and explicit-stream same-direction copies.
Explicit-stream opposite-direction copies have slopes near zero.
Reversing the mover reverses the affected copy direction, while increasing the D2H victim size from 4100 bytes to 1\,MiB leaves the near-unit slope unchanged.

\noindent
\textbf{Stream priority.}
The backend low-priority H2D configuration is delayed identically to the explicit-stream H2D victim
(slope 1.0009, $R^2=1.0000$).
Changing CUDA stream priority therefore does not mitigate the measured same-direction interference, consistent with the documented behavior that stream priorities affect compute-kernel scheduling but not H2D or D2H transfers~\citep{nvidia_cuda_runtime_api}.

\noindent
\textbf{Granularity and the limit of a byte ceiling.}
The H2D sweep in Figure~\ref{fig:h2d-exposure} fixes total movement bytes and varies the submission ceiling.
For the unbounded mover, the slope against remaining logical-job duration is 1.0009 ($R^2=1.0000$); every tested bounded ceiling gives slope $\le0.004$ and $R^2\le0.06$.
Thus, the logical-job-scale signature disappears at every tested ceiling.

A byte ceiling does not, however, provide a latency bound.
At 4\,MiB, the across-launch mean of per-launch maximum victim latency is 12.8\,ms while the median is 1.18\,ms, because one of the 17 valid launches records an approximately 200\,ms wait.
The event is retained rather than trimmed and motivates prediction~P3 in Section~\ref{sec:problem_predictions}.

\subsection{PBSI Bottleneck Relocation}
\label{app:pbsi_decomposition}

PBSI is implemented as described in Appendix~\ref{app:pbsi_implementation}.
The movement workload is unchanged, and output readback retains its dependency on inference completion.
Table~\ref{tab:app_pbsi_causal} reports signed changes in mean host-visible time per iteration at selected runtime boundaries relative to the matched no-movement configuration.

\begin{table}[t]
\centering
\small
\caption{
PBSI latency decomposition (ms per iteration).
Rows are selected host-visible boundaries; the input-side row uses the loop-level input/preparation boundary (\texttt{pi}), not the step-level H2D-copy metric.
Boundary changes can include waits inherited from predecessors and do not sum to the iteration-time change.
}
\label{tab:app_pbsi_causal}
\begin{tabular}{lrr}
\toprule
Metric & Stock & PBSI \\
\midrule
Mean iteration-time increase
  & $+3.6445$ & $+3.3587$ \\
\midrule
\multicolumn{3}{l}{\textit{Movement-induced penalty}} \\
Input-side path
  & $+0.9604$ & $+0.0303$ \\
FULL graph replay
  & $+0.1201$ & $+0.0142$ \\
Sampler
  & $+0.8284$ & $+0.0193$ \\
\texttt{AsyncOutput.\_\_init\_\_}
  & $+0.5589$ & $+2.5672$ \\
\bottomrule
\end{tabular}
\end{table}

PBSI removes most upstream exposure: the input-side, graph-replay, and sampler penalties all decrease substantially.
The mean iteration-time penalty, however, changes only from $+3.64$ to $+3.36$\,ms, while the output-readback boundary increases from $+0.56$ to $+2.57$\,ms.
Thus, removing legacy-stream exposure reveals a downstream same-direction bottleneck.
This experiment is separate from the factorial evaluation in Section~\ref{sec:eval-mechanism}.

\subsection{Conditional Exposure Model}
\label{app:exposure_proofs}

This section states the conditions behind the model in
Sections~\ref{sec:problem_modes} and~\ref{sec:problem_relocation} and proves the relocation proposition.

\noindent
\textbf{Definitions.}
For movement unit $u$ with recorded interval $[a_u,c_u)$ and a foreground operation $o$ issued at time $t$, residual occupation is $\rho_u(t)$ from Equation~\ref{eq:residual_occupation}.
Let $T_o(\mathcal{M})$ and $T_o(\varnothing)$ be the latency of $o$ under optional movement and its matched no-movement reference, measured using the same timing boundary.
The observed excess is
\[
    X_o=T_o(\mathcal{M})-T_o(\varnothing).
\]
For data-ready operations issued during movement, the local model is Equation~\ref{eq:exposure_model},
\[
    X_o(t)=\beta_\kappa+
           \alpha_\kappa\rho_u(t)+
           \varepsilon_o(t),
\]
with $\mathbb{E}[\varepsilon_o\mid\rho_u,\kappa]=0$.
The configuration index $\kappa$ specifies operation, direction, stream, and measurement configuration.

\noindent
\textbf{Readiness adjustment.}
If an operation has an independent readiness wait $g$, the idealized incremental delay from movement is
\begin{equation}
    \max(g,\rho)-g=[\rho-g]_+ ,
    \label{eq:readiness_adjusted}
\end{equation}
rather than $\rho$.
All probe victims in Appendix~\ref{app:primitive_streams} are data-ready at issue ($g=0$).

\begin{proposition}[Conditional bottleneck relocation]
\label{prop:bottleneck_relocation}
Let $p$ precede $q$ on a foreground dependency path, with $q$ issued immediately upon $p$'s completion.
Suppose an intervention removes $\delta>0$ of $p$'s excess and advances $q$'s issue time from $t_q$ to $t_q-\delta$.
Assume both executions use the same no-movement references, $q$ is data-ready at both issue times, its coefficients $\alpha_q,\beta_q$ are unchanged, and the movement interval $[a_u,c_u)$ is fixed with
\(
    a_u\le t_q-\delta<t_q<c_u.
\)
Then
\begin{equation}
    (X'_p+X'_q)-(X_p+X_q)
    =-(1-\alpha_q)\delta+\Delta\varepsilon_q,
    \label{eq:bottleneck_relocation}
\end{equation}
where
\(
    \Delta\varepsilon_q
    =
    \varepsilon'_q(t_q-\delta)-\varepsilon_q(t_q).
\)
\end{proposition}

\begin{proof}
By assumption,
\(
    X'_p-X_p=-\delta.
\)
Since $q$ is data-ready and the movement interval is fixed,
\(
    \rho_u(t_q-\delta)-\rho_u(t_q)=\delta.
\)
Applying Equation~\ref{eq:exposure_model} at the two issue times gives
\(
    X'_q-X_q
    =
    \alpha_q\delta+\Delta\varepsilon_q.
\)
Adding the two changes yields
Equation~\ref{eq:bottleneck_relocation}.
\end{proof}

If $|\Delta\varepsilon_q|\le\eta$, the change in total excess differs from $-(1-\alpha_q)\delta$ by at most $\eta$.
Thus, when $\alpha_q\simeq1$, an upstream saving can reappear as downstream waiting.
The result requires the same active movement interval and a data-ready downstream operation.
With an independent readiness wait $g_q$, readiness slack can absorb some or all of the issue-time advance.

\noindent
\textbf{Boundary measurements.}
Host-visible boundary measurements can include waits inherited from predecessors, so the entries in
Table~\ref{tab:app_pbsi_causal} are not additive components of iteration latency.
The PBSI measurements are consistent with the relocation mechanism but do not supply the paired issue-time conditions needed to test
Equation~\ref{eq:bottleneck_relocation} quantitatively.
Section~\ref{sec:eval-mechanism} tests the corresponding system-level complementarity of stream isolation and bounded submissions.

\noindent
\textbf{What bounding does and does not bound.}
Equation~\ref{eq:active_unit_residual} bounds the residual of the identified active unit.
It does not guarantee service at the next boundary or bound waiting across successive units.
A byte ceiling therefore provides no deterministic service-time or ITL bound.

%% file: 092_app_proposal.tex
\section{BOLT-KV Implementation Details}
\label{app:bolt_details}

This appendix gives the implementation details supporting Section~\ref{sec:method}.
The key distinction is between the boundary that permits the next movement unit to be issued and the condition that establishes completion of the logical job.

\subsection{Stream Isolation}
\label{app:pbsi_implementation}

Protection-Boundary-Aware Stream Isolation (PBSI) moves the latency-critical vLLM inference path to one persistent explicit non-blocking CUDA stream $S$.
The path includes input H2D, preparation kernels, model execution including CUDA graph replay, logits, and sampling.
Keeping the dependent path on one stream preserves execution order without introducing an intermediate synchronization edge.

Output readback retains its existing copy stream.
Its dependency on inference completion is retargeted from the legacy inference stream to $S$:
\begin{equation}
    \texttt{output\_copy\_stream.wait\_stream}(S).
    \label{eq:app_pbsi_dependency}
\end{equation}
The mandatory D2H operation and the inference--readback dependency are otherwise unchanged.

The prototype creates $S$ during worker initialization, before warmup and CUDA-graph capture, so warmup, graph construction, replay, and steady-state inference use the same stream configuration.
No PBSI modification is applied to SGLang: the measured path already uses explicit streams, and its existing CC-specific readback worker remains enabled and unmodified.

\subsection{Bounded Submissions and Completion}
\label{app:bounded_implementation}

For a logical movement job containing $B$ bytes, BOLT-KV constructs ordered submission units with sizes $b_k$ satisfying
\begin{equation}
    \sum_k b_k=B,
    \qquad
    b_k\le q_{\max},
    \label{eq:app_quantum_partition}
\end{equation}
whenever the backend's atomic granularity permits the ceiling.
For a byte-addressable mover,
\begin{equation}
    b_k=\min(q_{\max},B-o_k),
    \qquad
    o_{k+1}=o_k+b_k,\quad o_1=0,
    \label{eq:app_byte_partition}
\end{equation}
until the original range is covered.

For indivisible objects, consecutive objects are grouped without exceeding the ceiling whenever possible.
If one object exceeds $q_{\max}$, it remains the minimum feasible unit and is reported as exceeding the configured ceiling.
For Qwen3-8B, the evaluated vLLM KV-store backend exposes 2.25\,MiB blocks, so a 4\,MiB ceiling permits one block per submission.
A block can contain multiple backend views and copy descriptors; the ceiling applies to their total submitted bytes.

Partitioning preserves the selected source and destination ranges,
logical order, and the completion dependency covering all units of the job.
These are per-job properties; movement accounting across serving runs is defined in Appendix~\ref{app:evaluation_details}.

\noindent
\textbf{Work-conserving issuance.}
BOLT-KV issues the next unit as soon as its predecessor reaches the backend-specific issuance boundary, without intentional idling or a foreground-priority gate.
This is the sense in which the mover is \emph{work-conserving}; movement throughput is measured separately.
Algorithm~\ref{alg:app_bounded_movement} summarizes the policy.

\begin{algorithm}[h]
\caption{Bounded movement with backend-specific issuance boundaries}
\label{alg:app_bounded_movement}
\begin{algorithmic}[1]
\Require Eligible job $J$, ceiling $q_{\max}$, backend $\mathcal{B}$
\State $\mathcal{U}\gets\textsc{Partition}(J,q_{\max})$
\For{unit $u\in\mathcal{U}$ in logical order}
    \State Issue $u$ on the existing movement path
    \State Advance after $\mathcal{B}$'s issuance boundary
\EndFor
\State Retain $\mathcal{B}$'s logical-job completion dependency
\State Report completion only when that dependency is satisfied
\end{algorithmic}
\end{algorithm}

Table~\ref{tab:app_execution_boundaries} shows that the implementations share the same submission policy but not an identical synchronization primitive.
An issuance boundary determines when the \emph{next} unit may be submitted; it does not redefine logical-job completion.

\begin{table}[t]
\centering
\small
\caption{
Backend-specific issuance and completion semantics.
Host-call return is an issuance boundary where used, not a
device-completion condition.
}
\label{tab:app_execution_boundaries}
\begin{tabular}{@{}p{0.23\linewidth}p{0.33\linewidth}p{0.36\linewidth}@{}}
\toprule
Implementation
& Next-unit issuance boundary
& Logical-job completion \\
\midrule

vLLM controlled replay
& Wait for the current unit to complete on the movement stream.
& The final unit's stream completion establishes job completion. \\

SGLang controlled replay
& Advance after the protected D2H host call returns.
& Drain the movement stream after the final unit. \\

vLLM KV-store backend
& Advance after the current \texttt{cuMemcpyBatchAsync} call returns.
& Observe the original per-job completion event recorded after the
  final submission. \\

H2D restoration component
& Advance after the current protected H2D host call returns.
& Wait for completion on the H2D stream after the final submission. \\

\bottomrule
\end{tabular}
\end{table}

A submission may contain multiple copy descriptors.
BOLT-KV reaches the specified issuance boundary between calls rather than placing all descriptors in one large submission or immediately enqueueing the full sequence.

In the vLLM KV-store backend, the wrapper invokes the existing
\texttt{copy\_blocks} routine on successive groups of blocks.
Each invocation issues a \texttt{cuMemcpyBatchAsync} call, and the original per-job completion event is recorded only after the final invocation.
Host-call return therefore permits the next submission, while the existing event determines logical store completion.

The independent SGLang boundary probe in Appendix~\ref{app:sglang_pressure} supports host-call return as the issuance boundary on that measured path: for a 4\,MiB D2H unit, host-call p50 is 1.052\,ms versus 1.056\,ms including completion.
Detailed drain measurements appear in Table~\ref{tab:app_eval_sglang_boundary}.
These measurements do not imply that host return generally establishes device completion.
Applying BOLT-KV to another backend therefore requires validating its issuance boundary separately from its logical-job completion condition.

\subsection{Operating Point and Calibration Audit}
\label{app:q_selection}

The headline experiments use $q_{\max}=4\,\mathrm{MiB}$, fixed during preliminary development.
The launch-level records underlying that preliminary choice are unavailable, so we do not reconstruct or retrospectively justify the choice from later measurements.

To assess submission granularity independently of end-to-end serving, we conduct a separate calibration audit using a bulk D2H mover and a small latency-critical D2H victim.
For each candidate ceiling, we run 20 independent launches and measure both victim latency and realized movement throughput, since finer submissions can reduce interference at the cost of additional submission overhead.

Let $L_p(q)$ denote victim p99 latency and $\mu(q)$ movement throughput for candidate ceiling $q$, with unbounded references $L_{p,0}$ and $\mu_0$.
For
\(
    \mathcal{Q}=\{2,4,8,16\}\,\mathrm{MiB},
\)
the primary rule selects the largest candidate satisfying
\begin{equation}
    L_p(q)\le 2\,\mathrm{ms},
    \qquad
    \frac{\mu(q)}{\mu_0}\ge 0.95.
    \label{eq:app_q_primary}
\end{equation}

If no candidate satisfies both criteria, the pre-defined fallback admits candidates satisfying
\begin{equation}
    \frac{\mu(q)}{\mu_0}\ge 0.80,
    \qquad
    \frac{L_{p,0}}{L_p(q)}\ge 5,
    \label{eq:app_q_fallback_constraints}
\end{equation}
and selects the admitted candidate maximizing
\begin{equation}
    U(q)
    =
    \frac{\mu(q)/\mu_0}{L_p(q)/L_{p,0}}.
    \label{eq:app_q_fallback}
\end{equation}

Table~\ref{tab:calibration-audit} reports the audit measurements.
Victim p99 is computed within each launch over 600 D2H victim calls and then averaged across launches.
Movement throughput is normalized within each launch by its own unbounded reference before averaging.
Brackets denote 95\% percentile-bootstrap confidence intervals of the across-launch mean.
The unbounded references are $L_{p,0}=120.0$\,ms and
$\mu_0=4.31$\,GB/s.

\begin{table}[h]
\centering
\small
\caption{
Calibration audit for submission-ceiling selection.
}
\label{tab:calibration-audit}
\begin{tabular}{lrr}
\toprule
Submission ceiling & Victim p99 (ms) & $\mu(q)/\mu_0$ \\
\midrule
Unbounded & 120.034 [119.973, 120.107] & 1.000 \\
2\,MiB    & 1.283 [1.277, 1.288]       & 0.847 [0.846, 0.848] \\
4\,MiB    & 2.266 [2.261, 2.272]       & 0.898 [0.897, 0.899] \\
8\,MiB    & 4.230 [4.222, 4.239]       & 0.946 [0.945, 0.948] \\
16\,MiB   & 8.158 [8.145, 8.172]       & 0.965 [0.961, 0.967] \\
\bottomrule
\end{tabular}
\end{table}

No candidate satisfies both primary criteria.
The 2\,MiB setting meets the latency criterion but not the throughput-retention criterion; 16\,MiB meets the latter but not the former.
The 4\,MiB and 8\,MiB settings satisfy neither: 4\,MiB exceeds the latency threshold by 0.27\,ms, while 8\,MiB misses the throughput threshold by 0.004.
All four candidates satisfy the fallback constraints, which select 2\,MiB by maximizing $U(q)$.

This later audit does not alter the headline configuration: the serving experiments retain the 4\,MiB setting fixed before their measurements.
Section~\ref{sec:eval-serving} and Appendix~\ref{app:granularity} separately evaluate sensitivity to submission size.
The same 4\,MiB headline ceiling is used for SGLang and H2D restoration; for Qwen3-8B on the vLLM KV-store backend, indivisible 2.25\,MiB blocks make one block the effective submission unit under this ceiling.

\subsection{Confidential-Computing Boundary}
\label{app:cc_boundary}

PBSI changes stream placement within the existing GPU execution context, and bounded submissions retain the existing protected CPU--GPU transfer path.
Neither the additional CUDA stream nor the recovery scratch allocation defines a new security domain.
BOLT-KV changes scheduling within the existing confidential-computing boundary.

%% file: 093_app_eval.tex
\section{Additional Evaluation Details}
\label{app:evaluation_details}

This appendix gives the experimental settings, estimators, and additional controls supporting Section~\ref{sec:evaluation}.
Mechanism probes and BOLT-KV implementation details are described in Appendices~\ref{app:mechanism_details} and~\ref{app:bolt_details}, respectively.

\subsection{Experimental Setup and Estimators}
\label{app:eval_setup}

All Section~\ref{sec:evaluation} experiments use an NVIDIA H100 NVL with GPU confidential computing enabled and driver 595.71.05. Unless otherwise stated, experiments use Qwen3-8B in BF16. The vLLM experiments use vLLM 0.28.0 and PyTorch 2.13.0. Serving experiments maintain four continuously decoding foreground requests unless stated otherwise.

Controlled-replay experiments fix logical movement sizes, ordering, and release rules within each operating point.
Backend experiments instead obtain movement jobs from the runtime's KV-store policy, so identical request arrivals need not produce identical selected movement work.

\noindent
\textbf{Statistics.}
Timing conventions follow Appendix~\ref{app:movement_occupation}.
Foreground throughput $\Theta$ is the number of tokens delivered to the client during the observation window divided by the window duration.
The independent process launch is the statistical unit; tokens,
iterations, transfer calls, and recovery events within one launch are repeated observations rather than independent replicates.

For matched serving experiments, the movement/no-movement ratio is formed within each seed block before aggregation:
\begin{equation}
    R_r
    =
    \frac{1}{n}
    \sum_{i=1}^{n}
    \frac{\Theta_{r,i}}{\Theta_{0,i}}.
    \label{eq:app_serving_ratio}
\end{equation}
Matched-block bootstrap resampling is used for paired ratios and contrasts; arm-specific summaries use independent-launch resampling.
Percentiles are computed within launch before across-launch aggregation, using the estimator specified for each experiment family.

\noindent
\textbf{Movement accounting.}
For controlled replay, \emph{offered} work has been released by the trace, \emph{issued} work has begun submission, and \emph{completed} work has satisfied the observed logical completion condition.
Backlog is released work not yet observed complete.
Windowed completions may include work released before the observation window, while work released near its end may complete afterward; completed/offered ratios are therefore not automatically cohort-completion fractions.

\noindent
\textbf{Factorial design.}
\label{app:component_factorial}
The component experiment in Section~\ref{sec:eval-mechanism} crosses legacy/PBSI inference with unbounded/bounded movement over 20 matched seed blocks.
Each movement arm is normalized by its corresponding no-movement control.
The interaction is the difference between the bounded-minus-unbounded effects under PBSI and legacy inference, estimated as $+0.083$.
Table~\ref{tab:factorial} reports the four arm-level results.
This experiment is separate from both the PBSI decomposition in Appendix~\ref{app:pbsi_decomposition} and the KV-store integration below.

\subsection{SGLang Validation and Movement Pressure}
\label{app:sglang_pressure}

\noindent
\textbf{Configuration.}
We use the public \texttt{cc-fixes-rebased} branch%
\footnote{\url{https://github.com/elvischenv/sglang/tree/cc-fixes-rebased}} 
at commit \texttt{64121c62a8dca7f5d1fdd39c8155ac3b8fc9da70}.
The existing CC readback worker is enabled and unchanged in every arm; no PBSI modification is applied.
The workload uses four streaming requests with 96-word prompts and 20-s measurement windows.

The replay mover accesses live KV buffers in the scheduler process and CUDA context.
The frozen trace contains 685 logical events: 36 exceed 4\,MiB and account for 82.2\% of total bytes, and the largest event is 499.5\,MiB. 
Both movement arms preserve the absolute release rule and event order, changing only submission granularity.

\noindent
\textbf{Host-return boundary.}
Table~\ref{tab:app_eval_sglang_boundary} reports the independent contiguous-buffer probe supporting host-call return as the issuance boundary on this measured path.

\begin{table}[t]
\centering
\small
\caption{
Independent SGLang boundary probe.
Durations are in milliseconds.
Ratio p95 is the p95 of per-transfer post-return-drain/total-duration ratios.
}
\label{tab:app_eval_sglang_boundary}
\begin{tabular}{lrrrr}
\toprule
Size
& Host-call p50
& Drain p95
& Total p50
& Ratio p95 \\
\midrule
4\,MiB
  & 1.052 & 0.0044 & 1.056 & 0.0042 \\
499.5\,MiB
  & 120.872 & 0.0194 & 120.889 & 0.0002 \\
\bottomrule
\end{tabular}
\end{table}

The ratio is computed per transfer before taking its percentile.
At 4\,MiB it satisfies the pre-defined $p95(\mathrm{drain}/\mathrm{total})\le0.10$ criterion.
This supports host-call return as the issuance boundary in this configuration; it does not imply that host return generally  stablishes device completion.

\noindent
\textbf{Serving results.}
The serving comparison uses 20 matched seed blocks per arm.
Table~\ref{tab:app_eval_sglang_replication} reports the resulting launch-level statistics.
The across-launch mean windowed completed movement is nearly identical: 25.76\,GB for the unbounded arm and 25.77\,GB for BOLT-KV.

\begin{table}[t]
\centering
\small
\caption{
SGLang serving results over 20 matched launches, with 95\% confidence intervals. 
ITL p99 is the mean of per-launch p99 values; Max ITL is the mean of per-launch maxima.
}
\label{tab:app_eval_sglang_replication}
\begin{tabular}{lrr}
\toprule
Metric & Unbounded & BOLT-KV \\
\midrule
Serving ratio $R$
  & $0.7848\ [0.7834,0.7859]$
  & $0.9972\ [0.9954,0.9987]$ \\
ITL p99 (ms)
  & $101.41\ [96.02,107.74]$
  & $8.023\ [7.962,8.072]$ \\
ITL max (ms)
  & $217.51\ [212.91,222.36]$
  & $28.91\ [8.85,58.86]$ \\
\bottomrule
\end{tabular}
\end{table}

At this operating point, the two arms receive nearly the same offered movement work.
The unbounded arm has zero final logical backlog in all launches.
The bounded arm has median final backlog zero and mean backlog 0.05 events, reflecting one residual event in one launch.
We therefore do not interpret finite-window completion counts as exact equality of completed movement.

\noindent
\textbf{Readback exposure.}
The mechanism study uses 20 independent instrumented launches per movement arm.
A readback is active when movement is in progress at readback issue.
For launch $i$, let $c_i$ denote its inactive readback baseline and define
\begin{equation}
    X_i^{\max}
    =
    \max_{r\in\mathrm{active}_i}
    T_{\mathrm{copy}}(r)-c_i.
    \label{eq:readback_max_excess}
\end{equation}
Table~\ref{tab:app_eval_sglang_mechanism} reports across-launch mean $\pm$ SD.

\begin{table}[t]
\centering
\small
\caption{
SGLang readback statistics over 20 independent launches.
Latency values are in milliseconds; values are mean $\pm$ SD.
}
\label{tab:app_eval_sglang_mechanism}
\begin{tabular}{lrr}
\toprule
Metric & Unbounded & BOLT-KV \\
\midrule
Inactive readback p50
  & $0.1325 \pm 0.0048$
  & $0.1337 \pm 0.0061$ \\
Active readback p99
  & $83.76 \pm 19.02$
  & $1.510 \pm 0.026$ \\
Mean maximum excess
  & $109.57 \pm 14.69$
  & $1.512 \pm 0.058$ \\
Slope vs.\ remaining logical event
  & $1.0061 \pm 0.0082$
  & $0.00207 \pm 0.00042$ \\
$R^2$ vs.\ remaining logical event
  & $0.9886 \pm 0.0272$
  & $0.0388 \pm 0.0149$ \\
\bottomrule
\end{tabular}
\end{table}

For the bounded arm, regression against the remaining active submission unit retains a weaker relationship, with slope $0.733 \pm 0.034$ and $R^2=0.439 \pm 0.060$.
We interpret this as residual unit-scale dependence rather than a precise scheduling law.

Rare long serving stalls remain possible after bounding: the bounded serving arm has a mean launch-maximum ITL of 28.9\,ms but a median of 9.14\,ms because an approximately 200\,ms excursion is retained rather than trimmed.
Readback-call excess is therefore not an upper bound on end-to-end ITL.

\noindent
\textbf{Pressure and schedule cost.}
\label{app:eval_sglang_pressure_full}
The pressure study uses 20 matched launches per arm at each operating point.
Offered load is normalized by the independently measured 499.5\,MiB D2H rate of 4.3351\,GB/s, giving normalized offered duties 0.149, 0.298, and 0.597.
This is an offered byte-rate normalization, not measured Copy Engine utilization.
Table~\ref{tab:schedule_cost} summarizes the resulting movement-schedule cost.

\begin{table}[t]
\centering
\small
\caption{
Movement-schedule cost on SGLang.
Occupancy is the fraction of the observation window spent inside movement host calls, not physical engine utilization.
Lateness is measured against the absolute release schedule.
}
\label{tab:schedule_cost}
\begin{tabular}{crrrrr}
\toprule
Offered duty
& \shortstack{Occupancy\\bulk}
& \shortstack{Occupancy\\BOLT}
& \shortstack{BOLT lateness\\p50 (ms)}
& \shortstack{BOLT lateness\\p99 (ms)}
& \shortstack{Final backlog\\mean (events)} \\
\midrule
0.149 & 0.134 & 0.160 & 0.135 & 522  & 0.00 \\
0.298 & 0.320 & 0.355 & 0.137 & 1267 & 0.00 \\
0.597 & 0.604 & 0.772 & 564.8 & 2255 & 0.10 \\
\bottomrule
\end{tabular}
\end{table}

BOLT-KV remains close to its no-movement serving baseline across these points, while lateness grows substantially at the highest offered load.
Nonzero final backlog is also observed there, so these finite operating points do not establish a maximum sustainable movement rate.

Windowed byte accounting is phase-sensitive.
At the highest pressure, the cross-arm offered-work ratio is approximately 0.956, and bounded-arm completed/offered accounting can exceed one because windowed completions may include work released outside the corresponding finite-window cohort.
We therefore do not use such ratios as direct evidence of movement retention.

\subsection{vLLM KV-Store Validation and Granularity}
\label{app:granularity}

For Qwen3-8B, the KV-store integration in Table~\ref{tab:serving_results} uses the backend's indivisible 2.25\,MiB blocks under the fixed 4\,MiB operating point, yielding one block per bounded submission.
Checks verify partition coverage, block ordering, and retention of the existing logical completion dependency.
An offline check over 5,000 synthetic partitioning jobs reports no partition failures, and serving launches report no client errors or unexpected preemptions.

The integration uses 20 matched seed blocks.
The serving ratio is $0.801$ [0.797, 0.806] for Stock and $0.885$ [0.881, 0.890] for BOLT-KV; the direct paired comparison gives a BOLT-KV/Stock ratio of $1.106$ [1.098, 1.112].
The corresponding latency results are reported in Table~\ref{tab:serving_results}.

\noindent
\textbf{Separate granularity study.}
This sensitivity experiment uses 20 matched launches per configuration, each with its own no-store control.
It uses a heavier store-inducing workload than the headline integration: 26 background requests of about 3.5K prompt tokens (221 KV blocks each) released on an absolute 0.385-s schedule, compared with 52 requests of about 0.9K tokens (55 blocks each) under a back-pressured schedule in the headline integration.
One unbounded submission therefore moves about 497\,MiB rather than 124\,MiB.
Absolute Stock latency values from the two experiments are consequently interpreted only against their own contemporaneous controls.
Table~\ref{tab:app_vllm_granularity} summarizes serving performance across the tested submission sizes.

\begin{table}[t]
\centering
\small
\caption{
vLLM KV-store granularity study.
Each configuration uses 20 matched launches and its own no-store control;
ITL p99 is the mean of per-launch p99 values.
This workload is separate from the headline KV-store integration.
}
\label{tab:app_vllm_granularity}
\begin{tabular}{lrr}
\toprule
Submission unit & Serving ratio $R$ & ITL p99 (ms) \\
\midrule
Unbounded & 0.687 & 281.27 \\
2.25\,MiB & 0.801 & 102.92 \\
4.5\,MiB  & 0.778 & 105.31 \\
9\,MiB    & 0.747 & 108.70 \\
18\,MiB   & 0.733 & 104.37 \\
\bottomrule
\end{tabular}
\end{table}

Every tested bounded size improves $R$ and reduces ITL p99 relative to the unbounded arm.
Among bounded configurations, smaller units favor throughput while ITL p99 remains similar across the tested range.

\subsection{Second Model: Llama-3.1-Nemotron-Nano-8B}
\label{app:second_model}

To test whether the headline effects extend beyond Qwen3-8B, we repeat the SGLang controlled-replay and vLLM KV-store experiments with Llama-3.1-Nemotron-Nano-8B%
\footnote{\url{https://build.nvidia.com/nvidia/llama-3_1-nemotron-nano-8b-v1}}.
The model uses a Llama-3.1 architecture with 32 layers and 2.0\,MiB KV blocks, so the 4\,MiB ceiling admits two blocks per submission.
For SGLang, we replay the same frozen 685-event D2H trace (byte-identical, including SHA-256) with the same seeds, windows, and estimators.
For vLLM, we retain the same request workload and runtime configuration while exercising the model's native KV-store lifecycle and block geometry.

We preregistered throughput improvement and ITL p99 reduction in each runtime before the second-model measurements.
All four paired effects have the predicted direction, with 95\% confidence intervals excluding the corresponding nulls.
The paired BOLT-KV-minus-Stock ITL-p99 differences are $-80.5$\,ms [$-85.1$, $-74.9$] for SGLang and $-12.1$\,ms [$-12.6$, $-11.7$] for vLLM.
Table~\ref{tab:second_model} summarizes the headline results.

\begin{table}[t]
\centering
\small
\setlength{\tabcolsep}{3.5pt}
\caption{
Headline effects on a second 8B model (20 matched seed blocks per arm; all launches valid).
For Nemotron, $R$ is mean [95\% CI], and paired throughput ratios are BOLT-KV/Stock within seed block.
Max ITL is the mean of per-launch maxima.
Qwen3-8B results use the same experiments as Table~\ref{tab:serving_results} and are included for reference.
}
\label{tab:second_model}
\begin{tabular}{llrrrr}
\toprule
& & \multicolumn{2}{c}{\textbf{Qwen3-8B}}
& \multicolumn{2}{c}{\textbf{Nemotron-Nano-8B}} \\
\textbf{Runtime} & \textbf{Metric}
& \textbf{Stock} & \textbf{BOLT-KV}
& \textbf{Stock} & \textbf{BOLT-KV} \\
\cmidrule(lr){1-2}
\cmidrule(lr){3-4}
\cmidrule(lr){5-6}
\multirow{4}{*}{SGLang}
& $R$          & 0.785 & 0.997 & 0.779 [0.778, 0.781] & 0.993 [0.991, 0.995] \\
& ITL p99 (ms) & 101.4 & 8.0   & 88.5  & 8.0 \\
& Max ITL (ms) & 217.5 & 28.9  & 246.3 & 29.3 \\
& Paired ratio & \multicolumn{2}{c}{1.271}
               & \multicolumn{2}{c}{1.274 [1.271, 1.278]} \\
\midrule
\multirow{4}{*}{vLLM}
& $R$          & 0.801 & 0.885 & 0.932 [0.929, 0.934] & 0.952 [0.949, 0.955] \\
& ITL p99 (ms) & 73.7  & 41.4  & 35.4  & 23.3 \\
& Max ITL (ms) & 280.2 & 69.2  & 84.2  & 38.5 \\
& Paired ratio & \multicolumn{2}{c}{1.106}
               & \multicolumn{2}{c}{1.022 [1.018, 1.025]} \\
\bottomrule
\end{tabular}
\end{table}

On SGLang, where the offered movement is byte-identical across models, unbounded throughput ratios are also similar ($R=0.785$ versus $0.779$), while BOLT-KV restores both models to within 1\% of their respective no-movement baselines.
The close agreement shows similar unbounded degradation and recovery toward baseline with BOLT-KV across both models under the same offered transfer workload.

On vLLM, the runtime realizes a different store workload because the two tokenizers produce different token counts for the same prompts.
Stock interference is smaller for Nemotron ($R=0.932$), and the corresponding improvement is also smaller:
BOLT-KV provides a 2.2\% paired throughput gain while reducing ITL p99 by $1.5\times$ and mean launch-maximum ITL by $2.2\times$.
The direction nevertheless matches the pre-registered prediction.

The second model also exercises a different backend granularity: each bounded vLLM submission contains two 2.0\,MiB KV blocks rather than the single 2.25\,MiB block used by Qwen3-8B.
This indicates that the byte-ceiling abstraction carries over to a submission that groups multiple backend blocks.

All launches are retained. In SGLang, one BOLT-KV launch exhibits a movement-lateness excursion with a p50 of 9.4\,s, and three launches finish with one backlogged event. Separately, foreground launch-maximum ITL varies across launches: its mean is 29.3\,ms and its median is 9.2\,ms, indicating that rare foreground tail excursions remain.

\subsection{8K Recovery Under Concurrent Decoding}
\label{app:recovery}

\noindent
\textbf{Setup and validation.}
We compare no recovery, Reprefill with prefix caching disabled,
Stock Restore, and BOLT-KV Restore while four unrelated requests decode.
Both restore arms use the same selected KV layout and transfer path, with 576 host and scratch blocks, allocation-bounds checks, and restored-byte validation.
The scratch destination avoids writes into foreground-owned KV, and restored state is not re-entered into attention.
CPU KV preparation precedes the timed experiment, which excludes the preceding D2H store.
The experiment therefore measures the H2D transfer component of recovery; eviction and restoration are evaluated separately.

\noindent
\textbf{Reprefill configuration.}
The frozen Reprefill arm uses vLLM 0.28.0 with chunked prefill enabled, \texttt{max\_num\_batched\_tokens=8192}, prefix caching disabled, and \texttt{max\_tokens=1} for the recovery request.
The tokenized recovery input contains approximately 8381 tokens.
Client ITL traces are consistent with a large first prefill chunk followed by a small remainder.

\noindent
\textbf{Protocol and metrics.}
The reported campaign contains 20 independent launches per arm, 80 launches in total.
Each launch completes four recovery events on a common 6-s absolute schedule.
All 80 launches are valid, with no replacement or censoring.

For event $i$, the fixed observation slot is $W_i=[t_i,t_i+6\,\mathrm{s})$.
Let $N_{r,\ell,i}$ and $N_{0,\ell,i}$ denote foreground token counts for recovery arm $r$ and its matched control in launch block $\ell$.
Fixed-slot foreground retention is
\begin{equation}
    S_{r,\ell}
    =
    \frac{\sum_i N_{r,\ell,i}}
         {\sum_i N_{0,\ell,i}}.
    \label{eq:app_recovery_slot_metrics}
\end{equation}
Launch-level values are aggregated before statistical inference.

\emph{Progress during recovery} separately compares foreground generation during the actual recovery intervals with the matched control expectation for those same intervals.
It is not the fixed-slot retention $S_{r,\ell}$.
Primary recovery latency $T_{\mathrm{ext}}$ spans action dispatch to observed completion, using the same external timing boundary for every recovery method.

\noindent
\textbf{Rare Stock stall and table conventions.}
One Stock Restore launch has mean external recovery time of approximately 7.0\,s, compared with approximately 690\,ms for a typical Stock launch.
It completes all four events and is retained without replacement, producing the difference between Stock's mean and median in Table~\ref{tab:app_recovery_contrasts}.
Confidence intervals use launch-level bootstrap resampling, and maximum ITL denotes the mean of per-launch maxima over the fixed observation slots.

\begin{table}[t]
\centering
\small
\setlength{\tabcolsep}{2pt}
\caption{8K recovery results over 20 independent launches per method. Bracketed values are 95\% confidence intervals.
}
\label{tab:app_recovery_contrasts}
\begin{tabular}{lrrr}
\toprule
Metric
& Reprefill
& Stock Restore
& BOLT-KV Restore \\
\midrule
$T_{\mathrm{ext}}$ mean (ms)
  & $457.6\ [456.9,458.3]$
  & $1049.8\ [690.1,1717.7]$
  & $799.5\ [759.9,868.0]$ \\

$T_{\mathrm{ext}}$ median (ms)
  & $457.4$
  & $690.1$
  & $761.2$ \\

Foreground progress during recovery
  & $7.64\%\ [7.46,7.83]$
  & $9.88\%\ [1.92,20.74]$
  & $22.67\%\ [20.28,26.66]$ \\

%Foreground service retained over fixed slots
Fixed-slot foreground retention
  & $92.78\%\ [92.49,93.09]$
  & $89.09\%\ [88.15,90.70]$
  & $89.81\%\ [89.48,90.15]$ \\

ITL samples $>100$\,ms
  & $0.1490\%$
  & $0.1485\%$
  & $0$ \\

Mean launch maximum ITL (ms)
  & $546.8\ [546.0,547.8]$
  & $652.4\ [584.1,687.1]$
  & $47.34\ [46.95,48.00]$ \\
\bottomrule
\end{tabular}
\end{table}

\noindent
\textbf{Smaller-budget comparison.}
After the frozen campaign, we preregistered an additional comparison that changed only \texttt{max\_num\_batched\_tokens} from 8192 to 2048, with a matched control.
Both attempted launches failed during initial prefill, before any recovery event, at the assertion \texttt{request.num\_output\_placeholders >= 0} in vLLM's async scheduler.
The failure reproduced in 3/3 standalone runs without instrumentation, plugins, or concurrent requests.
Diagnostic runs also failed at budget 4096, whereas budget 8192 completed normally.
The two aborted launches are retained separately from the 80 valid launches reported above; none of those 80 launches was replaced.
We therefore report no recovery comparison against Reprefill with a smaller prefill budget.

%% file: references.bib
@inproceedings{kwon2023vllm,
  author    = {Woosuk Kwon and
               Zhuohan Li and
               Siyuan Zhuang and
               Ying Sheng and
               Lianmin Zheng and
               Cody Hao Yu and
               Joseph E. Gonzalez and
               Hao Zhang and
               Ion Stoica},
  title     = {Efficient Memory Management for Large Language Model Serving with {PagedAttention}},
  booktitle = {Proceedings of the 29th Symposium on Operating Systems Principles},
  series    = {SOSP '23},
  pages     = {611--626},
  year      = {2023},
  publisher = {ACM},
  doi       = {10.1145/3600006.3613165}
}

@inproceedings{sheng2023flexgen,
  author    = {Ying Sheng and
               Lianmin Zheng and
               Binhang Yuan and
               Zhuohan Li and
               Max Ryabinin and
               Beidi Chen and
               Percy Liang and
               Christopher R{\'e} and
               Ion Stoica and
               Ce Zhang},
  title     = {{FlexGen}: High-Throughput Generative Inference of Large Language Models with a Single {GPU}},
  booktitle = {Proceedings of the 40th International Conference on Machine Learning},
  series    = {Proceedings of Machine Learning Research},
  volume    = {202},
  pages     = {31094--31116},
  year      = {2023},
  publisher = {PMLR}
}

@inproceedings{qin2025mooncake,
  author    = {Ruoyu Qin and
               Zheming Li and
               Weiran He and
               Jialei Cui and
               Feng Ren and
               Mingxing Zhang and
               Yongwei Wu and
               Weimin Zheng and
               Xinran Xu},
  title     = {Mooncake: Trading More Storage for Less Computation---A {KVCache}-centric Architecture for Serving {LLM} Chatbot},
  booktitle = {23rd USENIX Conference on File and Storage Technologies},
  series    = {FAST '25},
  pages     = {155--170},
  year      = {2025},
  publisher = {USENIX Association}
}

@article{cheng2025lmcache,
  author  = {Yuhan Liu and
             Yihua Cheng and
             Jiayi Yao and
             Yuwei An and
             Xiaokun Chen and
             Shaoting Feng and
             Yuyang Huang and
             Samuel Shen and
             Rui Zhang and
             Kuntai Du and
             Junchen Jiang},
  title   = {{LMCache}: An Efficient {KV} Cache Layer for Enterprise-Scale {LLM} Inference},
  journal = {arXiv preprint arXiv:2510.09665},
  year    = {2025},
  eprint  = {2510.09665},
  archivePrefix = {arXiv},
  primaryClass  = {cs.LG}
}

@inproceedings{park2026confidential,
  author    = {Eunseong Park and
               Timo Thans and
               Vishnu Kumar Kalidasan and
               Qinghao Hu and
               Wenjie Xiong},
  title     = {An Empirical Study of {LLM} Serving in Confidential {GPUs}},
  booktitle = {2026 IEEE International Symposium on Performance Analysis of Systems and Software},
  series    = {ISPASS},
  pages     = {311--322},
  year      = {2026},
  publisher = {IEEE},
  doi       = {10.1109/ISPASS69572.2026.00038}
}

@article{yin2026serialized,
  author  = {Hang Yin and Kevin Wang},
  title   = {The Serialized Bridge: Understanding and Recovering {LLM} Serving Performance under Blackwell {GPU} Confidential Computing},
  journal = {arXiv preprint arXiv:2606.23969},
  year    = {2026},
  eprint  = {2606.23969},
  archivePrefix = {arXiv},
  primaryClass  = {cs.DC}
}

@misc{asad2026benchmarking,
  title        = {Benchmarking Confidential Computing Performance on
                  {NVIDIA} Blackwell {GPU}s},
  author       = {Amean Asad and Ansgar Grunseid},
  year         = {2026},
  eprint       = {2608.26575},
  archivePrefix= {arXiv},
  primaryClass = {cs.DC},
  url          = {https://arxiv.org/abs/2608.26575v2}
}

@inproceedings{dynamicinfer2026,
  title     = {DynamicInfer: Runtime-Aware Sparse Offloading for LLMs Inference on a Consumer-Grade GPU},
  author    = {Zhu, Zhui and Zhang, Weichen and Zhou, Zhenghan and Liu, Yunhao and Dang, Fan},
  booktitle = {International Conference on Learning Representations},
  year      = {2026}
}

@inproceedings{semanticparallelism2026,
  title     = {Semantic Parallelism: Redefining Efficient MoE Inference via Model-Data Co-Scheduling},
  author    = {Li, Yan and Zhang, Zhenyu and Wang, Zhengang and Chen, Pengfei and Zheng, Pengfei},
  booktitle = {International Conference on Learning Representations},
  year      = {2026}
}

@manual{nvidia_cuda_programming_guide,
  title        = {{CUDA C++ Programming Guide}},
  author       = {{NVIDIA Corporation}},
  organization = {NVIDIA Corporation},
  edition      = {Release 13.0},
  year         = {2025},
  url          = {https://docs.nvidia.com/cuda/archive/13.0.0/cuda-c-programming-guide/index.html}
}

@misc{nvidia_h100_cc,
  author       = {Emily Apsey and Phil Rogers and Michael O'Connor and Rob Nertney},
  title        = {Confidential Computing on NVIDIA H100 GPUs for Secure and Trustworthy AI},
  howpublished = {NVIDIA Technical Blog},
  year         = {2023},
  month        = aug,
  url          = {https://developer.nvidia.com/blog/confidential-computing-on-h100-gpus-for-secure-and-trustworthy-ai/}
}

@article{zhao2026strait,
  author  = {Haidong Zhao and Nikolaos Georgantas},
  title   = {{Strait}: Perceiving Priority and Interference
             in {ML} Inference Serving},
  journal = {arXiv preprint arXiv:2604.28175},
  year    = {2026}
}

@article{meng2026chunkflow,
  author  = {Han Meng and Danny Willow Liu and Dong Li},
  title   = {{ChunkFlow}: Communication-Aware Chunked Prefetching
             for Layerwise Offloading in Distributed Diffusion
             Transformer Inference},
  journal = {arXiv preprint arXiv:2605.11335},
  year    = {2026}
}

@inproceedings{tan2025pipellm,
  title     = {{PipeLLM}: Fast and Confidential Large Language Model
               Services with Speculative Pipelined Encryption},
  author    = {Yifan Tan and Cheng Tan and Zeyu Mi and Haibo Chen},
  booktitle = {Proceedings of the 30th ACM International Conference on
               Architectural Support for Programming Languages and Operating
               Systems, Volume 1},
  pages     = {843--857},
  year      = {2025},
  doi       = {10.1145/3669940.3707224}
}

@manual{nvidia_cuda_runtime_api,
  author       = {{NVIDIA Corporation}},
  title        = {{CUDA Runtime API}},
  organization = {NVIDIA Corporation},
  year         = {2025},
  note         = {CUDA Toolkit 13.0.0},
  url          = {https://docs.nvidia.com/cuda/archive/13.0.0/cuda-runtime-api/index.html}
}

@inproceedings{hao2025omnikv,
  title     = {{OmniKV}: Dynamic Context Selection for Efficient Long-Context {LLMs}},
  author    = {Hao, Jitai and Zhu, Yuke and Wang, Tian and Yu, Jun and Xin, Xin and Zheng, Bo and Ren, Zhaochun and Guo, Sheng},
  booktitle = {The Thirteenth International Conference on Learning Representations},
  year      = {2025},
  url       = {https://openreview.net/forum?id=ulCAPXYXfa}
}

@inproceedings{mao2026icecache,
  title     = {{IceCache}: Memory-Efficient {KV}-cache Management for Long-Sequence {LLMs}},
  author    = {Mao, Yuzhen and Wang, Qitong and Ester, Martin and Li, Ke},
  booktitle = {The Fourteenth International Conference on Learning Representations},
  year      = {2026},
  url       = {https://openreview.net/forum?id=yHxSKM9kdr}
}

@inproceedings{wu2026louiskv,
  title     = {{LouisKV}: Efficient {KV} Cache Retrieval for Long Input-Output Sequences},
  author    = {Wu, Wenbo and Si, Qingyi and Pan, Xiurui and Wang, Ye and Zhang, Jie},
  booktitle = {The Fourteenth International Conference on Learning Representations},
  year      = {2026},
  url       = {https://openreview.net/forum?id=6RJ8fZwm4P}
}

@inproceedings{liu2026freekv,
  title     = {{FreeKV}: Boosting {KV} Cache Retrieval for Efficient {LLM} Inference},
  author    = {Liu, Guangda and Li, Chengwei and Ning, Zhenyu and Lin, Jing and Yao, Yiwu and Ke, Danning and Guo, Minyi and Zhao, Jieru},
  booktitle = {The Fourteenth International Conference on Learning Representations},
  year      = {2026},
  url       = {https://openreview.net/forum?id=wXAn7orB1H}
}

@inproceedings{qin2025cake,
  title     = {{CAKE}: Cascading and Adaptive {KV} Cache Eviction with Layer Preferences},
  author    = {Qin, Ziran and Cao, Yuchen and Lin, Mingbao and Hu, Wen and Fan, Shixuan and Cheng, Ke and Lin, Weiyao and Li, Jianguo},
  booktitle = {The Thirteenth International Conference on Learning Representations},
  year      = {2025},
  url       = {https://openreview.net/forum?id=EQgEMAD4kv}
}

@inproceedings{staniszewski2026kvtc,
  title     = {{KV} Cache Transform Coding for Compact Storage in {LLM} Inference},
  author    = {Staniszewski, Konrad and {\L}a{\'n}cucki, Adrian},
  booktitle = {The Fourteenth International Conference on Learning Representations},
  year      = {2026},
  url       = {https://arxiv.org/abs/2511.01815}
}

@inproceedings{zheng2024sglang,
  title     = {{SGLang}: Efficient Execution of Structured Language Model Programs},
  author    = {Zheng, Lianmin and Yin, Liangsheng and Xie, Zhiqiang and Sun, Chuyue and Huang, Jeff and Yu, Cody Hao and Cao, Shiyi and Kozyrakis, Christos and Stoica, Ion and Gonzalez, Joseph E. and Barrett, Clark and Sheng, Ying},
  booktitle = {Advances in Neural Information Processing Systems},
  volume    = {37},
  year      = {2024}
}

@inproceedings{yuan2026dualmap,
  title     = {{DualMap}: Enabling Both Cache Affinity and Load Balancing for Distributed {LLM} Serving},
  author    = {Yuan, Ying and Zuo, Pengfei and Wang, Bo and Chen, Zhangyu and Tan, Zhipeng and Yu, Zhou},
  booktitle = {The Fourteenth International Conference on Learning Representations},
  year      = {2026},
  url       = {https://openreview.net/forum?id=zCadrJ32Xn}
}

@inproceedings{li2025scbench,
  title     = {{SCBench}: A {KV} Cache-Centric Analysis of Long-Context Methods},
  author    = {Li, Yucheng and Jiang, Huiqiang and Wu, Qianhui and Luo, Xufang and Ahn, Surin and Zhang, Chengruidong and Abdi, Amir H. and Li, Dongsheng and Gao, Jianfeng and Yang, Yuqing and Qiu, Lili},
  booktitle = {The Thirteenth International Conference on Learning Representations},
  year      = {2025},
  url       = {https://openreview.net/forum?id=gkUyYcY1W9}
}

@inproceedings{agrawal2024sarathi,
  title     = {Taming Throughput-Latency Tradeoff in {LLM} Inference with {Sarathi-Serve}},
  author    = {Agrawal, Amey and Kedia, Nitin and Panwar, Ashish and Mohan, Jayashree and Kwatra, Nipun and Gulavani, Bhargav S. and Tumanov, Alexey and Ramjee, Ramachandran},
  booktitle = {18th USENIX Symposium on Operating Systems Design and Implementation (OSDI 24)},
  pages     = {117--134},
  publisher = {USENIX Association},
  year      = {2024}
}
